\documentclass[aps,prl,reprint,amsmath,amssymb,nofootinbib,floatfix,nobibnotes,longbibliography]{revtex4-2}
\usepackage[T1]{fontenc}
\usepackage{newtxtext}
\usepackage{newtxmath}
\usepackage{graphicx,microtype,xcolor}
\usepackage[pdftitle={Probing Magic-State Complexity with the Critical Transverse-Field Ising Chain},hidelinks]{hyperref}
\newcommand{\ket}[1]{\lvert #1\rangle}
\newcommand{\bra}[1]{\langle #1\rvert}
\newcommand{\braket}[2]{\langle #1\vert #2\rangle}
\newcommand{\ev}[1]{\langle #1\rangle}
\newcommand{\tr}{\operatorname{Tr}}
\newcommand{\dd}{\mathcal D}
\newcommand{\reg}{\mathcal R}
\newcommand{\all}{\mathcal Q}
\newcommand{\eqn}[1]{Eq.~(\ref{#1})}
\newcommand{\at}{\alpha_T}
\newcommand{\wh}{\widehat w_N}

\newcommand{\Hh}{\mathsf H}
\newcommand{\ex}{\mathbb E}
\newcommand{\En}{\chi_{\rm ens}}
\newcommand{\Tn}{\ket{T}^{\otimes n}}
\newcommand{\lead}[1]{\emph{#1.}---}

\newcommand{\matel}[3]{\langle#1\vert#2\vert#3\rangle}
\newcommand{\Tr}{\operatorname{Tr}}
\newcommand{\HH}{\mathsf{H}}
\newcommand{\E}{\mathbb{E}}
\newcommand{\al}{\alpha_T}
\begin{document}
\title{Probing Magic-State Complexity with the Critical Transverse-Field Ising Chain}
\date{\today}

\author{Mian Zhu}
\author{Jianhong He}\email{hejianhong@scu.edu.cn}
\author{Yan He}\email{heyan\_ctp@scu.edu.cn}
\affiliation{College of Physics, Sichuan University, Chengdu, Sichuan 610065, China}

\begin{abstract}

Stabilizer states make quantum matter classically simulable but carry no magic. Whether superposing a few of them can capture a critical ground state is unknown. For the transverse-field Ising chain, we prove that subexponential stabilizer expansions beat the single-stabilizer energy bound for fixed gain per spin if and only if $n$ copies of
the magic state $\ket{T}$ admit a subexponential-rank approximation.
Unconditionally, expansions with $o(N^2/\log N)$ terms are locked to that bound,
so a continuous transition appears as a spurious first-order jump. Energy thus
becomes a tomography-free probe of magic-state complexity.
\end{abstract}

\maketitle

\lead{Introduction} Stabilizer states, the Clifford images of $\ket{0}^{\otimes N}$ on $N$ spins, can be handled efficiently by a classical computer and accommodate arbitrarily high spatial entanglement in descriptions of quantum many-body matter \cite{Qian2024,Sun2025}. They fail, however, when local non-Clifford correlations (``magic'') are present. One strategy to restore magic is the coherent stabilizer expansion \cite{Bravyi2019,Anand2025,Filip2026}, expressing a trial state as $\ket{\psi}=\sum_{j=1}^{r} c_j \ket{s_j}$ with stabilizer vectors $\ket{s_j}$ and complex amplitudes $c_j$, so that its stabilizer rank $\chi(\psi)$, the minimum number of terms spanning $\ket{\psi}$, is at most $r$ \cite{Bravyi2019}. Because the true ground state $\ket{\Psi_0}$ is generically unknown, one optimizes both the states $\ket{s_j}$ and the coefficients $c_j$ variationally to minimize the energy per spin $e\equiv E/N$ \cite{Filip2026}. Matching $e$ is a much weaker requirement than approximating $\ket{\Psi_0}$: even when $\ket{\Psi_0}$ carries extensive magic \cite{Oliviero2022}, deep in either gapped phase a single stabilizer state ($r=1$) closely reproduces the exact $e$ of $\ket{\Psi_0}$ while having vanishing overlap with it. An exponential budget (trivially $r=2^N$ computational-basis states) represents $\ket{\Psi_0}$ exactly. We therefore ask whether a subexponential budget $r_N=2^{o(N)}$, i.e., $(\log_2 r_N)/N\to0$, can likewise eliminate the variational error in $e$ in the thermodynamic limit, especially at a quantum critical point.

\begin{figure*}[t]
	\includegraphics[width=\linewidth]{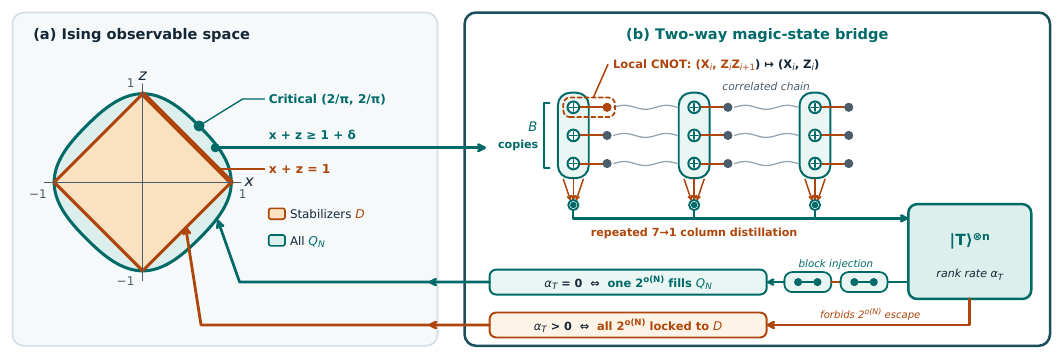}
	\caption{\label{fig:geom} (a) Unrestricted observable region $\all_N$ [shown in its thermodynamic limit $\all_\infty$, outer curve, \eqn{exact}] versus stabilizer diamond $\dd$, showing the critical ground state $(2/\pi,2/\pi)$, ceiling $x+z=1$, and excess $x+z\ge 1+\delta$. (b) Two-way bridge: local CNOTs compress neighbor pairs across $B$ copies for column-wise $7\to1$ distillation toward $\ket T$ (governed by rate $\at$), while $\ket T$ gate injection into local spin blocks fills $\all_N$ when $\at=0$.}
\end{figure*}

This question is nontrivial even for the one-dimensional transverse-field Ising chain, an exactly solvable model~\cite{Pfeuty1970} realized with trapped ions, superconducting circuits, and Rydberg atoms~\cite{Kim2010,Kim2023,Zhang2025} and used to test spin-based stabilizer methods~\cite{Sun2025,Filip2026}. While experiments quantify magic on quantum hardware via multi-copy or randomized stabilizer-R\'enyi-entropy protocols~\cite{Oliviero2022npj,Haug2023,Haug2026}, such nonlinear measures do not determine whether low-rank states can match a variational energy density. Two single-copy tools each cover part of our problem. In many-body physics, local-observable witnesses tolerate arbitrary spin correlations along the chain, but they bound only convex stabilizer mixtures~\cite{Macedo2026}~[Fig.~\ref{fig:geom}(a)] or the stabilizer nullity~\cite{Lyu2026}; since even two stabilizer terms ($r=2$) can already maximize the nullity, neither approach constrains coherent expansions. In quantum information, Clifford magic-state distillation~\cite{Reichardt2005} preserves stabilizer-rank bounds across coherent superpositions, but it assumes independent single-qubit inputs rather than a correlated chain. Bridging the two approaches is therefore a natural route to an answer.

In this Letter, we construct such a bridge [Fig.~\ref{fig:geom}(b)]. Non-Clifford correlations can hide in two-spin Ising bonds even when individual spins carry no magic. We therefore pair neighboring spins and apply one layer of CNOT gates to compress each bond interaction onto a single spin. To overcome the correlations within a single chain, we stack independent copies into an array and run Clifford magic-state distillation down each column. This transfers any exponential lower bound on the approximate stabilizer rank of $\Tn$, the $n$-fold tensor power of the magic state $\ket T=(\ket0+e^{i\pi/4}\ket1)/\sqrt2$, to the chain via conditional entropy.

We show that the converse also holds, which upgrades the bound to an exact equivalence. In the thermodynamic limit, subexponential stabilizer expansions ($r=2^{o(N)}$) are confined to the single-stabilizer energy bound if and only if approximating $\Tn$ at fixed error requires exponential stabilizer rank; otherwise a single $2^{o(N)}$ budget recovers the entire exact observable region. Moreover, reaching a low-energy density with any fixed probability $0<p<1$ costs exactly the same exponential rank rate as reaching it in the mean energy. If recent planar-tensor bounds on $\Tn$~\cite{OpenAI2026,Liu2026,Lu2026,Labib2026} hold, they select the exponential-rank branch and imply a persistent critical energy cusp. Our results tie the question of whether Clifford entanglement can substitute for local critical magic directly to universal magic-state complexity, and they turn simple energy measurements into quantitative probes of stabilizer rank.

\lead{Model and stabilizer geometry} Consider an even ring of $N\ge4$ spins (all limits below take even $N\to\infty$) with Pauli operators $X_i,Z_i$ ($Z\ket0=\ket0$, $X\ket0=\ket1$) and $h,J>0$,
\begin{equation}
	H_N(h,J)=-\sum_{i=1}^N(hX_i+JZ_iZ_{i+1}) ~,~ Z_{N+1}=Z_1 ~.
	\label{Ham}
\end{equation}
Measuring all spins along $X$ in one preparation and along $Z$ in another, i.e., with two measurement settings, determines the spatial averages $x\equiv N^{-1}\sum_{i=1}^N\ev{X_i}$ and $z\equiv N^{-1}\sum_{i=1}^N\ev{Z_iZ_{i+1}}$, which fix the energy per spin $e=-hx-Jz$. Whatever its entanglement, any single stabilizer state ($r=1$) has Pauli expectations in $\{0,\pm1\}$, with at most one nonzero value on each anticommuting pair $(X_i,Z_iZ_{i+1})$. Single stabilizers and their mixtures~\cite{Macedo2026} are therefore confined to the diamond $\dd=\{(x,z):|x|+|z|\le1\}$~[Fig.~\ref{fig:geom}(a)]. At criticality ($h=J$), we define $\wh\equiv -H_N(J,J)/(NJ)$ and the score $s\equiv\ev{\wh}=x+z$, so that $e=-Js$. No single stabilizer state beats $e=-J$, and any gain per spin requires $s>1$.

How many stabilizer terms are needed for a finite gain per spin as $N\to\infty$? Two intuitions point in opposite directions. The cost could be exponential, $r_N=2^{\Omega(N)}$, because extensive critical magic \cite{Oliviero2022} seems to require modifying a finite fraction of all $N$ spins at once. A subexponential cost $r_N=2^{o(N)}$ is also plausible, since coherent stabilizer subspaces lower finite-chain energy densities~\cite{Filip2026} and each entangled stabilizer term already correlates all $N$ spins globally. Two elementary trial states outside $\dd$ illustrate this tension. First, the unentangled non-stabilizer product $\ket\theta^{\otimes N}$ with $\ket\theta=\cos(\pi/12)\ket0+\sin(\pi/12)\ket1$ dresses every spin to reach $(x,z)=(1/2,3/4)$, sustaining a finite per-spin gain $x+z-1=1/4$ with zero entanglement~\cite{Dowling2004,Supp}, but it uses $2^N$ computational-basis stabilizers $\{\ket0,\ket1\}^{\otimes N}$. Second, superposing just $N+1$ computational-basis stabilizers already escapes $\dd$ on any even ring of $N\ge6$. With $\ket{\mathbf 0}=\ket0^{\otimes N}$,
\begin{equation}
	\ket{\psi_N}=\frac{1}{\sqrt 2}
	\left(\ket{\mathbf 0}+\frac{1}{\sqrt N}\sum_{i=1}^N X_i\ket{\mathbf 0}\right)
	\label{flip}
\end{equation}
gives $x=1/\sqrt N$ and $z=1-2/N$~\cite{Supp}, because each $X_i\ket{\mathbf 0}$ reverses two bonds and interferes with $\ket{\mathbf 0}$ under $X_i$. Its total critical energy gain $J(\sqrt N-2)$ grows without bound, yet its gain per spin, $x+z-1=N^{-1/2}-2/N$, vanishes as $N\to\infty$. The first state gives only a $2^N$-term upper bound for a finite gain per spin, and the second drifts back onto $(0,1)\in\dd$. The thermodynamic reach of general entangled expansions of rank $\chi(\psi)\le r_N$ therefore remains open.

\lead{The equivalence and critical anomalies} This question turns out to hinge on a well-known open problem in quantum-information complexity~\cite{Bravyi2019,Bravyi2016,Kalra2026}: the cost of globally approximating tensor powers $\Tn$ of the magic state $\ket T$. For a unit vector $\phi$, let $\chi_\eta(\phi)$ be the minimum stabilizer rank of a possibly unnormalized vector within global Euclidean distance $\eta$. Exponential scaling of $\chi_\eta(\Tn)$ with $n$ is widely expected~\cite{Bravyi2019,Bravyi2016}, but unconditional lower bounds have not ruled out subexponential growth~\cite{Kalra2026}. At any fixed $0<\eta<1$, this growth rate is captured by the asymptotic rate
\begin{equation}
\at=\lim_{n\to\infty}\frac1n\log_2\chi_\eta(\Tn) ~,
	\label{alpha}
\end{equation}
whose existence and $\eta$-independence are proved in End Matter. Exponential and subexponential growth correspond to $\at>0$ and $\at=0$, respectively.

Returning to the Ising chain, let $\all_N$ denote the convex region of all pairs $(x,z)$ attainable by arbitrary $N$-spin states~\cite{Zauner2016}~[Fig.~\ref{fig:geom}(a)], and let $\reg_N(r)\subseteq\all_N$ be the subset attained by normalized pure states of rank $\chi(\psi)\le r$. Our first result shows that the single rate $\at$ in \eqn{alpha} completely governs $\reg_N(r)$:

\textbf{Theorem 1.}
In Hausdorff distance $d_{\rm H}$,
\begin{equation}
	\at>0 \;\Longleftrightarrow\;
	\reg_N(r_N)\longrightarrow\dd
	\ \ \text{for all } 1\le r_N=2^{o(N)} ~.
	\label{diamond}
\end{equation}
If instead $\at=0$, a single budget $r_N=2^{o(N)}$ satisfies
\begin{equation}
	d_{\rm H} \left(\reg_N(r_N),\all_N\right)\longrightarrow0 ~.
	\label{other}
\end{equation}
Before proving Theorem~1, we note how it resolves the trial-state tension and what it implies for the variational transition across $h/J$. If $\at>0$, no amount of Clifford entanglement prevents $2^{o(N)}$ expansions from collapsing onto $\dd$ like $\ket{\psi_N}$, so reaching any fixed point outside $\dd$ costs $2^{\Omega(N)}$ terms. If $\at=0$, entangled $2^{o(N)}$ expansions reproduce the averages $(1/2,3/4)\notin\dd$ of $\ket\theta^{\otimes N}$.

\begin{figure}[t]
	\includegraphics[width=\columnwidth]{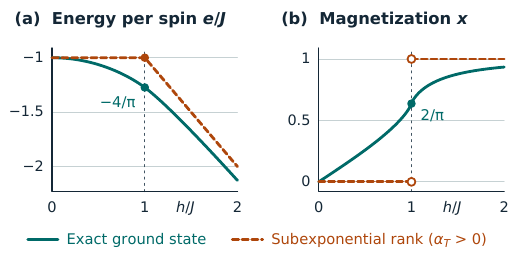}
	\caption{\label{fig:response} Thermodynamic-limit (a) energy per spin $e/J$ and (b) transverse magnetization $x$ versus $h/J$, for the exact ground state [\eqn{exact}, solid] and for $2^{o(N)}$ variational states when $\at>0$ [\eqn{cusp}, dashed]. Open circles at $h=J$ bound all $x\in[0,1]$ attainable by near-optimal rank-$1$ domain states.}
\end{figure}

Second, we compare with the exact ground state across $h/J$. Its energy per spin~\cite{Pfeuty1970},
\begin{equation}
	e_0(h,J)=-\frac1\pi\int_0^\pi
	\sqrt{h^2+J^2-2hJ\cos k} dk ~,
	\label{exact}
\end{equation}
sets the benchmark for a continuous quantum phase transition [solid curves in Fig.~\ref{fig:response}]: $e_0$ varies smoothly through $e_0(J,J)=-4J/\pi$ at criticality ($h=J$), with continuous transverse magnetization $-\partial_h e_0=2/\pi$ and critical bond correlation $z=2/\pi$. Now suppose we attempt to capture this transition variationally with any subexponential stabilizer expansion ($r_N=2^{o(N)}$). When $\at>0$, Theorem~1 confines $(x,z)\in\reg_N(r_N)$ to the diamond $\dd=\{|x|+|z|\le1\}$ as $N\to\infty$, where $e=-hx-Jz$ ($h,J>0$) is minimized at the top vertex $(0,1)$ for $h<J$ and at the right vertex $(1,0)$ for $h>J$. The thermodynamic minimum of the energy per spin is therefore attained at the single-stabilizer cusp [dashed curve in Fig.~\ref{fig:response}(a)],
\begin{equation}
	e_{\rm var}(h,J)\equiv\lim_{N\to\infty}\min_{\chi(\psi)\le r_N}e=-\max(h,J) ~,
	\label{cusp}
\end{equation}
which misses the exact critical energy by $(4/\pi-1)J$. Any near-optimal trial state ($e=e_{\rm var}+o(1)$) at fixed $h\neq J$ is thus forced to $x\to0$ for $h<J$ and $x\to1$ for $h>J$, so the continuous critical point appears as a first-order magnetization jump~[Fig.~\ref{fig:response}(b)].

At the critical point $h=J$, $e_{\rm var}=-J$ along the entire edge $x+z=1$ ($x,z\ge0$). One might hope to tune a rank-$1$ domain state, which polarizes part of the ring along $+X$ and the rest along $Z$, to $x=2/\pi$ and recover the exact critical magnetization. Any state on $x+z=1$ that matches $x=2/\pi$, however, must degrade its bond correlation to $z=1-2/\pi$. For $\at>0$ and every $r_N=2^{o(N)}$, fitting both critical observables $(2/\pi,2/\pi)$ therefore leaves an irreducible error
\begin{equation}
	\lim_{N\to\infty}\min_{\chi(\psi)\le r_N}
	\max\bigl\{|x-2/\pi|,\,|z-2/\pi|\bigr\}
	=\frac2\pi-\frac12 ~,
	\label{fit}
\end{equation}
acquired at the point $(1/2,1/2)$.

\lead{Proof of Theorem 1} We prove Theorem~1 in both directions. For the forward direction ($\at>0\Longrightarrow\reg_N(r_N)\to\dd$), every point inside $\dd$ is already approachable at $r_N=1$ (End Matter), so we need only rule out states with $|x|+|z|\ge1+\delta$ for any fixed $0<\delta<4/\pi-1$ (the critical gain ceiling). Suppose such a state exists. We show that $\at>0$ then forces $(\log_2 r)/N$ above a positive constant, contradicting $r_N=2^{o(N)}$. Since $Z^{\otimes N}$ reverses $x$ alone and $X$ on even sites reverses $z$ alone without changing the rank, we may assume $s=\ev{\wh}\ge 1+\delta$. Splitting the sum in $\wh$ into odd and even sites gives two disjoint matchings of $m=N/2$ neighbor pairs, at least one with mean $\ev{X_i+Z_iZ_{i+1}}\ge 1+\delta$ [Fig.~\ref{fig:geom}(b)]. On that matching, a parallel layer of CNOT gates (control $i+1$, target $i$) maps $(X_i,Z_iZ_{i+1})\mapsto (X_i,Z_i)$, compressing $X_i+Z_iZ_{i+1}$ onto spin $i$ once the $m$ reference spins $i+1$ are discarded~\cite{Bravyi2019,Supp}. A randomized symmetrization~\cite{Reichardt2005,Supp} then brings every retained spin of the resulting state $\sigma$ to the same one-site reduced state $\omega(u_0)$ with $u_0=(1+\delta)/2>1/2$, where $\omega(u)\equiv[I+u(X+Z)]/2$ exceeds the single-qubit stabilizer threshold $\ev{X+Z}\le 1$.

The $m$ retained spins may remain correlated along the chain. We therefore stack $B$ independent copies of the symmetrized $m$-spin state into $m$ vertical columns, each with product marginal $\omega(u_0)^{\otimes B}$ [Fig.~\ref{fig:geom}(b)], and apply Reichardt's $7$-to-$1$ Clifford Steane-code distillation~\cite{Reichardt2005} down each column. In each round, this iterative Clifford protocol measures six Pauli parity checks on blocks of seven column qubits, accepts with probability $s(u)$, and outputs one qubit in $\omega(g(u))$, where
\begin{equation}
	s(u)=\frac{1+14u^4}{64} ~,~	g(u)=\frac{u^3(7+8u^4)}{1+14u^4} ~.
	\label{steane}
\end{equation}
Because $g(u)>u$ for every $u\in(1/2,1/\sqrt2)$~\cite{Supp}, the output of $g(u)$ is purer than its input, with fixed point $u=1/\sqrt2$ where $\omega(1/\sqrt2)$ becomes a pure magic state that is Clifford-equivalent to $\ket T$. Each column starts with arbitrarily many copies as $B\to\infty$, so we can repeat this $7$-to-$1$ step for $d$ rounds and drive the output polarization $u_d$ arbitrarily close to $1/\sqrt2$. Since each round keeps an average fraction $s(u)/7>0$ of its inputs, column $i$ retains an asymptotic mean fraction $f_d>0$ of surviving qubits per input spin~\cite{Supp}. Finally, because column $i$ is distilled using only its own pass/fail record $S_i$, its surviving outputs remain mutually independent in state $\omega(u_d)$ for any fixed outcome of $S_i$~\cite{Supp}.

To obtain a contradiction with $r=2^{o(N)}$, we rotate the $(X+Z)/\sqrt2$ eigenbasis onto the orthonormal basis $\{\ket T,Z\ket T\}$ with a single-qubit Clifford gate and measure every surviving qubit. Let $Y_i$ record column $i$'s measurement results, $Y=(Y_1,\dots,Y_m)$ the combined results of all $K$ surviving qubits (with mean count $\bar K\equiv\ex[K]$), and $S=(S_1,\dots,S_m)$ the pass/fail records of all columns. We bound the conditional Shannon entropy $\Hh(Y|S)$ from both sides. From above, column $i$'s surviving qubits conditioned on $S_i$ are independent rotated copies of $\omega(u_d)$, so each yields $Z\ket T$ with error probability $q_d=(1-\sqrt2 u_d)/2$ and binary Shannon entropy $h_2(q_d)$; subadditivity and dropping other columns' records then give the upper bound in \eqn{entropy}~\cite{Supp}. From below, the $B$ copies of our rank-$r$ state start at rank at most $r^B$ and undergo only Clifford gates, Pauli checks, and qubit discards, leaving the $K$ surviving qubits (conditioned on $S$) in a mixture of pure unit vectors $v$, each refined branch having rank $\chi(v)\le r^B$~\cite{Supp}. Since approximating $\ket T^{\otimes K}$ requires $\sim 2^{\at K}$ stabilizers [\eqn{alpha}], any unit vector $v$ must satisfy $|\braket{T^{\otimes K}}{v}|^2\le\chi(v)\,2^{-\at K}$; otherwise averaging Clifford-rotated copies of $v$ would approximate $\ket T^{\otimes K}$ with fewer terms [End Matter, \eqn{uncond_overlap}]. Because $Z$ flips are also Clifford, every $K$-qubit result in $\{\ket T,Z\ket T\}^{\otimes K}$ has conditional probability at most $P\le r^B 2^{-\at K}$. Hence $-\log_2 P\ge\at K-B\log_2 r$, which bounds $\Hh(Y|S)$ from below. Combining the two bounds gives
\begin{equation}
	\at\bar K-B\log_2 r\le\Hh(Y|S)\le\sum_i\Hh(Y_i|S_i)=\bar K\,h_2(q_d) ~,
	\label{entropy}
\end{equation}
where the final equality uses the conditional independence of surviving outputs within each column. Summing the mean surviving fraction $f_d$ over all $m=N/2$ columns gives $\bar K/B\to mf_d=(N/2)f_d$ as $B\to\infty$; dividing \eqn{entropy} by $BN$ and taking $B\to\infty$ yields
\begin{equation}
	\frac{\log_2 r}{N}\ge\frac{f_d}{2}\bigl[\at-h_2(q_d)\bigr] ~.
	\label{price}
\end{equation}
Whenever $\at>0$, we can choose $d$ large enough that $h_2(q_d)<\at$, since $u_d\to1/\sqrt2$ sends $q_d$ to $0$. The right-hand side is then a positive constant, contradicting $r=2^{o(N)}$ and proving ($\Longrightarrow$) of \eqn{diamond}.

For the ($\Longleftarrow$) direction, assume $\at=0$. Then $\Tn$ can be approximated within any fixed error $\eta>0$ at subexponential rank $\chi_\eta(\Tn)=2^{o(n)}$, as implied by \eqn{alpha}. At $n=N$, a single-qubit Clifford gate ($Y\mapsto Z$, $X\mapsto X$) maps $\ket T^{\otimes N}$ to $(x,z)=(1/\sqrt2,1/2)\notin\dd$. For small $\eta$, the rotated $2^{o(N)}$-term approximation shifts $x+z$ by at most $4\eta$ and stays outside $\dd$, which violates $\reg_N(r_N)\longrightarrow\dd$ and proves ($\Longleftarrow$) of \eqn{diamond}.

To prove \eqn{other}, we decompose the translation-averaged finite-block reduced state of any target into independent pure spin blocks, synthesize each block with universal Clifford+$T$ circuits~\cite{Boykin2000}, and inject all $T$ gates~\cite{Bravyi2016} from one shared $\ket T$-state register approximated at rank $2^{o(N)}$ when $\at=0$ (End Matter, Appendix~B).

\lead{Low-energy spectral weight} Theorem~1 constrains the mean energy per spin, which leaves open a loophole: superposing low- and high-energy states can place $(x,z)=(0,0)$ deep inside $\dd$ while yielding low energies with probability $1/2$, whereas a product state at $(0,0)$ has vanishing low-energy probability~\cite{Supp}. Could a $2^{o(N)}$ expansion bypass Theorem~1 by reaching low energy only with some fixed probability $0<p<1$? The following theorem rules this out:

\textbf{Theorem 2.} For every fixed $1<w<4/\pi$ and $0<p<1$, over even $N\to\infty$,
\begin{equation}
	R(w)\equiv\lim_{N\to\infty}\frac{\log_2 D_N(w)}{N}
	=\lim_{N\to\infty}\frac{\log_2 Q_N(w,p)}{N} ~,
	\label{spectral}
\end{equation}
where $R(w)$ is convex and nondecreasing, with $R(w)>0\Longleftrightarrow\at>0$. Here $D_N(w)$ and $Q_N(w,p)$ are the minimum rank $\chi(\psi)$ over normalized pure states satisfying $\ev{\wh}\ge w$ and $\ev{P_N(w)}\ge p$, where $P_N(w)$ is the orthogonal projector onto the $\wh\ge w$ eigenspace (so $\ev{P_N(w)}$ is the probability of measuring $\wh\ge w$).

Theorem~2 closes this loophole. When $\at>0$, even a state hiding at $(x,z)=(0,0)\in\dd$ cannot keep any fixed probability $p>0$ in the low-energy sector $\wh\ge w$ without paying the full exponential rank $2^{R(w)N+o(N)}$ required to reach $\ev{\wh}\ge w$ on average.

To prove Theorem~2, we first tile the ring with fixed-length blocks, which establishes the existence, convexity, and interior continuity of $R(w)$~\cite{Supp}. Applying the positive polynomial filter $(2I+\wh)^k$ at $k=\lfloor\sqrt N\rfloor$ expands into at most $2^{o(N)}$ Pauli strings, leaving $(\log_2\chi)/N$ asymptotically unchanged while exponentially amplifying higher-$\wh$ eigenstates. For fixed slack $\epsilon>0$ and $N\to\infty$, the filter converts probability $p>0$ on $\wh\ge w$ into mean score $\ge w-\epsilon$, and mean score $\ge w+\epsilon$ into probability $\to1$ on $\wh\ge w$ (End Matter, Appendix~C). Taking $\epsilon\downarrow0$ yields \eqn{spectral}, and \eqn{price} and \eqn{other} give $R(w)>0\Longleftrightarrow\at>0$, completing the proof of Theorem~2.

One loophole remains: could a statistical mixture $\rho$ of pure states of rank $\le r$ populate the low-energy sector more cheaply? Let $\En(\rho)$ denote the minimum such $r$, so that $\En(\rho)=1$ recovers stabilizer mixtures~\cite{Macedo2026}. By linearity of $\tr[\wh\rho]$ and $\tr[P_N(w)\rho]$, some pure member already meets any mean or probability threshold, so both rates in \eqn{spectral} are preserved under $\En(\rho)$. Moreover, pushing the filter degree to $k=\lfloor\kappa N\rfloor$ ($0<\kappa<1$; End Matter, Appendix~C) shows that for $\at>0$, every state obeys
\begin{equation}
	\tr[P_N(w)\rho]\le\En(\rho)\,2^{-b_w N}
	\label{excl}
\end{equation}
for some $b_w>0$ and all large $N$, giving exponential suppression for every subexponential budget $\En(\rho)=2^{o(N)}$.

Together, Theorems~1 and~2, with \eqn{excl} for mixed states, reduce the thermodynamic reach of $2^{o(N)}$ stabilizer expansions to a single question: is $\at>0$? Although this remains open, stabilizer-extent bounds on the Ising spectrum (End Matter, Appendix~D) already exclude wide subexponential regimes for both $\tr[\wh\rho]\ge w$ and $\tr[P_N(w)\rho]\ge p$. In particular, elementary Pauli elimination gives $\En(\rho)=\Omega(N)$ and certifies $\En(\rho)\ge29$ at $N=1000$ from two site-resolved Pauli readouts with $s\ge1.20$~\cite{Supp}, offering quantum simulators a rank witness that requires no tomography. Reference~\cite{Sinha2026} further upgrades the asymptotic scaling to $\En(\rho)=\Omega(N^2/\log N)$, locking all $o(N^2/\log N)$ budgets to the cusp \eqn{cusp}. Finally, recent developments in arithmetic tensor geometry~\cite{OpenAI2026,Liu2026,Lu2026,Labib2026} conditionally establish $\at>0$ (Appendix~A), extending the obstruction to all $2^{o(N)}$ expansions.

\lead{Conclusion and outlook} We have established an exact equivalence between the critical Ising chain and universal $\ket T$-state complexity: $2^{o(N)}$ stabilizer expansions escape $\dd$ or retain finite low-energy weight as $N\to\infty$ if and only if $\at=0$. Non-Clifford rank thus joins spatial entanglement as a fundamental challenge for quantum criticality. Macroscopic energy densities become probes of magic-state complexity, and subexponential stabilizer ans\"atze may misdiagnose continuous transitions as first-order jumps unless $\at=0$.

Experimentally, our results connect many-body simulators~\cite{Kim2010,Kim2023,Zhang2025} to magic-state processing from two sides. First, our reduction shows that critical spin chains harbor distillable magic hidden purely in intersite bonds: for any state with $s\ge 1+\delta$, one parallel CNOT layer and randomized symmetrization leave $N/2$ spins per copy in $\omega(u_0)$ at $u_0=(1+\delta)/2>1/2$ ($u_0=2/\pi$, or $0.95$ fidelity with a pure magic state, at criticality), supplying across stacked copies the product inputs required by the seven-qubit Steane code underlying logical distillation and cultivation experiments~\cite{Reichardt2005,Wang2026,Gidney2024,Rosenfeld2026,Rodriguez2025}, which the two-setting score $s_L>1$ certifies without tomography~\cite{Supp}. Second, while injecting $\ket T$ states prepares all of $\all_N$ at $2^{o(N)}$ rank when $\at=0$ [\eqn{other}], for $\at>0$ no state with $s\ge 1+\delta$ has subexponential rank; since $t$ $T$ gates generate rank at most $2^t$~\cite{Bravyi2016}, preparing such critical states requires $\Omega(N)$ magic states, so energy readouts directly lower-bound circuit magic cost.

Two open directions stand out. In higher dimensions, bond matchings extend our distillation bound to even-length $D$-dimensional periodic hypercubic lattices; for $\at>0$, the variational jump at $h=DJ$ would then shift away from the true quantum critical field $h_c>DJ$. Frustrated magnets, however, can beat every single stabilizer even when every two-spin marginal is a stabilizer mixture. While a concurrent local Pauli test~\cite{GenyueLiu2026} still excludes fixed per-spin gains at $2^{o(N)}$ rank on larger disjoint blocks (under its pure-state overlap assumption), deriving an explicit rate lower bound analogous to \eqn{price} beyond two-spin distillation remains open.

\lead{Acknowledgments} The work is supported by NSFC (12503005,11874272), Sichuan Science and Technology Program (2026NSFSC0804, 2026YFHZ0025), and the Fundamental Research Funds for the Central Universities (YJ202551).

\lead{AI Use Disclosure} Kimi K3.1 Pro and Google Gemini Carbon assisted with research planning and manuscript framing. OpenAI ChatGPT Codex Astra 6.3 assisted with problem formulation, mathematical derivations, literature synthesis, figure and verification scripts~\cite{Supp}, and drafting. The authors directed the research, independently verified all analytical proofs, numerical checks, and text, and take full responsibility for the manuscript.

\bibliography{ref}

\onecolumngrid
\vspace{6pt}
\begin{center}
	\textbf{\large End Matter}
\end{center}
\vspace{2pt}
\twocolumngrid

\setcounter{equation}{0}
\renewcommand{\theequation}{A\arabic{equation}}
\renewcommand{\theHequation}{A\arabic{equation}}
\emph{Appendix A: Existence of $\at$ and magic-state overlap bound.}---For any $n$-qubit unit vector $v$, set $F_n(v)=|\braket{T^{\otimes n}}{v}|^2$ and $G_n=\inf_{F_n(v)>0}\chi(v)/F_n(v)$, which obeys $G_{n+m}\le G_n G_m$ under tensor products. Fix $0<\eta<1$. Any (possibly unnormalized) vector $w$ with $\|\Tn-w\|\le\eta$ has unit direction $v=w/\|w\|$ satisfying $1-F_n(v)=\min_{c\in\mathbb C}\|\Tn-cv\|^2\le\eta^2$, so $\chi(w)\ge\chi(v)\ge(1-\eta^2)G_n$. Conversely, given a unit vector $v$ with $F_n(v)>0$, set $v'=v/\braket{T^{\otimes n}}{v}$ and sample $U\in\{I,e^{-i\pi/4}SX\}^{\otimes n}$ uniformly~\cite{Liu2026,Kalra2026}, with $e^{-i\pi/4}SX=(X+Y)/\sqrt2$. By Clifford unitarity, $Uv'$ keeps rank $\chi(v)$ and squared norm $\|v'\|^2=F_n(v)^{-1}$, while $\ex[U]=([I+(X+Y)/\sqrt2]/2)^{\otimes n}=(\ket T\bra T)^{\otimes n}$ gives mean $\ex[Uv']=\Tn$ and variance $F_n(v)^{-1}-1$. Therefore, averaging $L=\lceil1/(\eta^2 F_n(v))\rceil$ independent samples yields rank $\le L\chi(v)$ and mean squared error $(F_n(v)^{-1}-1)/L\le\eta^2$, proving
\begin{equation}
	(1-\eta^2)G_n\le\chi_\eta(\Tn)\le(1+\eta^{-2})G_n ~.
	\label{avg}
\end{equation}
By Fekete's subadditivity lemma on $\log_2 G_n\ge0$, the limit $\lim_{n\to\infty}n^{-1}\log_2 G_n=\inf_{n\ge1}n^{-1}\log_2 G_n$ exists; taking $n^{-1}\log_2$ of \eqn{avg} and letting $n\to\infty$ then squeezes $n^{-1}\log_2\chi_\eta(\Tn)$ to this common value, proving the existence and $\eta$-independence of $\at$ in \eqn{alpha}. In particular, $\chi(v)/F_n(v)\ge G_n\ge2^{\at n}$ gives
\begin{equation}
	F_n(v)\le\chi(v) 2^{-\at n}\ \ (n\ge0) ~.
	\label{uncond_overlap}
\end{equation}
Conversely, any bound $F_n(v)\le\chi(v)\,2^{-an}$ implies $G_n\ge2^{an}$ and hence $\at\ge a$. By this criterion, recent planar $\ket T$-network embeddings~\cite{Liu2026,Lu2026,Labib2026} establish $\at>0$ conditional on the planar-tensor inequalities of Ref.~\cite{OpenAI2026}.

\setcounter{equation}{0}
\renewcommand{\theequation}{B\arabic{equation}}
\renewcommand{\theHequation}{B\arabic{equation}}
\emph{Appendix B: Inner-diamond domains and block-injection error budget.}---Any target $(x_*,z_*)\in\dd$ is a convex combination of the four vertices $(\pm1,0)$ and $(0,\pm1)$, realized respectively by uniform $\ket+$, $\ket-$, ferromagnetic $\ket{00\dots}$, and alternating N\'eel $\ket{01\dots}$ domains. Partitioning an even $N$-spin ring into at most four contiguous even-length segments in these proportions reproduces $(x_*,z_*)$ up to $O(1/N)$ rounding and at most four domain walls, filling $\dd$ within $O(1/N)$ already at $r_N=1$ (and exactly at even $N\ge4$ for $r_N\ge3$~\cite{Supp}).

To prove \eqn{other} when $\at=0$, fix an even block size $\ell$ and accuracy $\epsilon>0$. Averaging the $\ell$-site marginals of any $N$-spin target state across all ring translations defines an $\ell$-spin state $\rho_\ell$ with exact field average $x$ and periodic-block bond average within $2/\ell$ of $z$. Drawing $k=\lfloor N/\ell\rfloor$ independent pure blocks from an ensemble for $\rho_\ell$ gives expected squared deviation at most $2/k$ on the mean pair, so some pure product $\bigotimes_{j=1}^k\ket{\phi_j}$ deviates by at most $\sqrt{2/k}$ per coordinate. By compactness and Clifford+$T$ universality~\cite{Boykin2000}, a finite $\epsilon$-net of circuits prepares each $\ket{\phi_j}$ within trace distance $\epsilon$ using at most $t$ magic states per block. We then splice those $k$ synthesized blocks into the $N$-spin ring and pad the remaining $N-k\ell<\ell$ sites with $\ket+$, shifting each ring coordinate by at most $2/\ell+2\ell/N$. We implement all $k$ block circuits via deterministic gate injection~\cite{Bravyi2016}, replacing $\ket T^{\otimes kt}$ by the normalized direction of an $\epsilon^2$-approximant. Since deterministic adaptive gate injection~\cite{Bravyi2016} succeeds on every measurement outcome in the ideal case, replacing $\ket T^{\otimes kt}$ by its $\epsilon^2$-approximant leaves, by unitarity, at least one outcome within global trace distance $\epsilon$. Since both trace-distance-$\epsilon$ steps shift Pauli averages by at most $2\epsilon$ each, the total error in $x$ and $z$ is at most
\begin{equation}
	4/\ell+2\ell/N+\sqrt{2/k}+4\epsilon ~,
	\label{block_err}
\end{equation}
at target-independent rank $\le\chi_{\epsilon^2}(\ket T^{\otimes kt})$. When $\at=0$, $N^{-1}\log_2\chi_{\epsilon^2}(\ket T^{\otimes kt})\to0$ as $N\to\infty$ at fixed $(\ell,\epsilon,t)$. Finally, stepping through a sequence of tolerances $\delta_m\downarrow0$ on successive $N$-intervals yields a single budget $r_N=2^{o(N)}$ with $d_{\rm H}(\reg_N(r_N),\all_N)\to0$.

\setcounter{equation}{0}
\renewcommand{\theequation}{C\arabic{equation}}
\renewcommand{\theHequation}{C\arabic{equation}}
\emph{Appendix C: Polynomial spectral-filtering bounds.}---In Theorem~2, $\|\wh\|\le2$ ensures $2I+\wh\ge0$. Given any normalized $\ket\psi$ with weight $p_0\equiv\ev{P_N(w_+)}>0$ above a cutoff $w_+>-2$, the filtered state $\ket{\psi_k}\equiv(2I+\wh)^k\ket\psi/\|(2I+\wh)^k\ket\psi\|$ has denominator $\|(2I+\wh)^k\ket\psi\|^2\ge p_0(2+w_+)^{2k}$. Meanwhile, for any lower cutoff $-2<w_-<w_+$, the numerator on the tail $\wh<w_-$ is at most $(2+w_-)^{2k}$, giving
\begin{equation}
	1-\bra{\psi_k}P_N(w_-)\ket{\psi_k}\le p_0^{-1}\left(\frac{2+w_-}{2+w_+}\right)^{2k} ~.
	\label{filter_tail}
\end{equation}
At $k=\lfloor\sqrt N\rfloor$, since the $2N$ Pauli terms in $\wh$ commute or anticommute and their squares equal $I$, $(2I+\wh)^k$ expands into at most $\sum_{j=0}^k\binom{2N}{j}=2^{o(N)}$ distinct Pauli strings, so $\chi(\psi_k)\le 2^{o(N)}\chi(\psi)$. We now apply \eqn{filter_tail} in both directions. Starting from $\ev{P_N(w)}\ge p$, taking $w_+=w$ and $w_-=w-\epsilon/2$ sends the right-hand side of \eqn{filter_tail} to $0$, giving filtered mean score $\bra{\psi_k}\wh\ket{\psi_k}\ge w-\epsilon$ for large $N$. Conversely, a state with $\ev{\wh}\ge w+\epsilon$ satisfies $\ev{P_N(w+\epsilon/2)}\ge\epsilon/[2(2-w-\epsilon/2)]>0$ because $\wh\le2$. Therefore, \eqn{filter_tail} with $w_+=w+\epsilon/2$, $w_-=w$ drives the filtered weight on $\wh\ge w$ above $p$. Sending $\epsilon\to 0^+$ via interior continuity of $R(w)$~\cite{Supp} proves \eqn{spectral}.

To deduce \eqn{excl} for any $w>1$ when $\at>0$, fix $1<u<w_-<\min(w,4/\pi)$, so $R(u)>0$ by Theorem~2. Choose $0<\kappa<1$ with $2h_2(\kappa/2)<R(u)/4$ so $\sum_{j=0}^{\lfloor\kappa N\rfloor}\binom{2N}{j}\le 2^{2N h_2(\kappa/2)}<2^{NR(u)/4}$, and pick $0<b_w<\min\{R(u)/4, 2\kappa\log_2[(2+w)/(2+w_-)]\}$. Any pure state $\ket\psi$ with $\chi(\psi)\le 2^{b_w N}$ and $\ev{P_N(w)}\ge 2^{-b_w N}$ would filter under $(2I+\wh)^{\lfloor\kappa N\rfloor}$ via \eqn{filter_tail} (at $w_+=w$) to mean score $\ge u$ at log-rank $<NR(u)/2$, contradicting \eqn{spectral}. Therefore, every pure state satisfies $\ev{P_N(w)}\le\chi(\psi)\,2^{-b_w N}$, which holds trivially when $\chi(\psi)>2^{b_w N}$ since $\ev{P_N(w)}\le 1$. Averaging over an optimal pure ensemble for $\rho$ then yields \eqn{excl}.

\setcounter{equation}{0}
\renewcommand{\theequation}{D\arabic{equation}}
\renewcommand{\theHequation}{D\arabic{equation}}
\emph{Appendix D: Rank lower bounds from exponential moments.}---To bound $\En(\rho)$ without assuming $\at>0$, write $M\equiv N\wh=\sum_{\alpha=1}^{2N}P_\alpha$, where $\{P_\alpha\}$ lists the $2N$ Ising terms $\{X_i,\,Z_iZ_{i+1}\}_{i=1}^N$. Expanding $e^{tM}$ ($t\ge0$) into ordered products of the $P_\alpha$'s, any product in which $P_\alpha$ appears $m_\alpha$ times has parity bitstring $v\in\mathbb F_2^{2N}$ ($v_\alpha=m_\alpha\bmod2$) and reduces to $W(v)\equiv\prod_{\alpha=1}^{2N} P_\alpha^{v_\alpha}$ up to a phase. For any single stabilizer state $\ket a$, $|\bra a W(v)\ket a|\in\{0,1\}$ equals $1$ only when the unsigned Pauli label of $W(v)$ lies in the $N$-dimensional stabilizer space of $\ket a$. Because $\prod_{i=1}^N(Z_i Z_{i+1})=I$ is the sole nontrivial relation among the $2N$ terms $\{P_\alpha\}$, this $\mathbb F_2$-linear label map on $v$ has a one-dimensional kernel, so the subspace $C\subseteq\mathbb F_2^{2N}$ of surviving bitstrings has dimension $d=\dim C\le N+1$.

Taking absolute values term by term in $\bra a e^{tM}\ket a$ and grouping ordered products by $(m_1,\dots,m_{2N})$ converts $t^k/k!$ into $\prod_\alpha(t^{m_\alpha}/m_\alpha!)$, so even and odd $m_\alpha$ sum to $\cosh t$ and $\sinh t$, respectively. Setting $u=\tanh t\in[0,1)$, we obtain
\begin{equation}
	\bra a e^{tM}\ket a\le\cosh^{2N}\!t\sum_{v\in C}u^{|v|}\le e^{(N+1)t}\cosh^{N-1}\!t ~.
	\label{mgf_stab}
\end{equation}
Here, projecting $C$ bijectively onto $d$ linearly independent coordinates never increases the Hamming weight $|v|$. Since $0\le u<1$, decreasing $|v|$ can only increase $u^{|v|}$, which bounds $\sum_{v\in C}u^{|v|}\le(1+u)^d\le(1+u)^{N+1}$ and yields \eqn{mgf_stab} via $\cosh t(1+\tanh t)=e^t$.

Now consider any unit vector $\ket\psi=\sum_{j} c_j\ket{s_j}$ of rank $\chi(\psi)\le r$. Applying the triangle inequality to $\|e^{tM/2}\ket\psi\|$ and minimizing over all stabilizer decompositions introduces the stabilizer extent $\xi(\psi)\equiv\min(\sum_j|c_j|)^2$~\cite{Bravyi2019}:
\begin{equation}
	\bra\psi e^{tM}\ket\psi=\bigl\|e^{tM/2}\ket\psi\bigr\|^2
	\le\xi(\psi)\max_{\ket a}\bra a e^{tM}\ket a ~.
	\label{extent_step}
\end{equation}
We eliminate one stabilizer ray $\ket{s_1}$ at a time via $\ket\psi=\ket{s_1}\braket{s_1}{\psi}+2\ex_{g\in H_{s_1}}\frac{I-g}{2}\ket\psi$, with $H_{s_1}$ the signed stabilizer group of $\ket{s_1}$. Combining $2\ex_g\bigl\|\frac{I-g}{2}\ket\psi\bigr\|^2=1-|\braket{s_1}{\psi}|^2$ with Cauchy--Schwarz~\cite{Supp} yields the elementary recurrence $\xi(\psi)\le 1+2(2^{r-1}-1)=2^r-1$. Together with stabilizer-code clustering, $\xi(\psi)\le 2^{12\sqrt{r\log_2(2r)}}$~\cite{Sinha2026}, we obtain $\xi(\psi)\le B(r)\equiv\min\{2^r-1,\,2^{12\sqrt{r\log_2(2r)}}\}$. We now combine this bound with a lower bound on $\tr(\rho e^{tM})$. First, averaging \eqn{extent_step} over an optimal pure ensemble for $\rho$ with $r=\En(\rho)$ and applying $\cosh t\le e^{t^2/2}$ gives the upper bound $\tr(\rho e^{tM})\le B(r)\,e^{(N+1)t+(N-1)t^2/2}$. Separately, we obtain the lower bound $\tr(\rho e^{tM})\ge b e^{tNw}$, using Jensen's inequality when $\tr(\wh\rho)\ge w$ ($b=1$) or truncating to the $\wh\ge w$ subspace when $\tr[P_N(w)\rho]\ge p$ ($b=p$).
Combining the two bounds yields
\begin{equation}
	b\,e^{tNw}\le\tr(\rho e^{tM})\le B(r)\,e^{(N+1)t+(N-1)t^2/2} ~.
	\label{mgf_master}
\end{equation}
Evaluating \eqn{mgf_master} at $t=[N(w-1)-1]_+/(N-1)$ gives $B(r)\ge b\exp\{[N(w-1)-1]_+^2/[2(N-1)]\}$. For fixed $w>1$ and $b>0$, the $2^r-1$ branch yields $r=\Omega(N)$ (and $r\ge\lceil\log_2(e^{199^2/1998}+1)\rceil=29$ at $N=1000$, $w=1.20$, $b=1$), while the clustering branch yields $r\log_2(2r)=\Omega(N^2)$, i.e., $r=\Omega(N^2/\log N)$. In particular, the mean bound ($b=1$) rules out any fixed $w>1$ for $r_N=o(N^2/\log N)$. Combined with Pauli sign flips ($Z^{\otimes N}$ and even-site $X$), this confines $|x|+|z|$ to $1+o(1)$ and thus proves \eqn{cusp} for all $r_N=o(N^2/\log N)$.

\clearpage
\onecolumngrid

\setcounter{page}{1}
\setcounter{secnumdepth}{2}
\setcounter{section}{0}
\setcounter{subsection}{0}
\setcounter{equation}{0}
\setcounter{figure}{0}
\setcounter{table}{0}
\renewcommand{\thepage}{S\arabic{page}}
\renewcommand{\thesection}{S\arabic{section}}
\renewcommand{\theHsection}{S\arabic{section}}
\renewcommand{\thesubsection}{\thesection.\arabic{subsection}}
\renewcommand{\theHsubsection}{S\arabic{section}.\arabic{subsection}}
\renewcommand{\theequation}{S\arabic{equation}}
\renewcommand{\theHequation}{S\arabic{equation}}
\renewcommand{\thefigure}{S\arabic{figure}}
\renewcommand{\theHfigure}{S\arabic{figure}}
\renewcommand{\thetable}{S\arabic{table}}
\renewcommand{\theHtable}{S\arabic{table}}
\makeatletter
\renewcommand{\p@subsection}{}
\renewcommand{\p@subsubsection}{}
\makeatother

\begin{center}
	\textbf{\large Supplemental Material for ``Probing Magic-State Complexity with the Critical Transverse-Field Ising Chain''}\\[8pt]
	{\normalsize Mian Zhu, Jianhong He, and Yan He}\\[2pt]
	{\small\itshape College of Physics, Sichuan University, Chengdu, Sichuan 610065, China}\\[2pt]
	{\small (Dated: \today)}\\[10pt]
	\begin{minipage}{0.86\textwidth}
	\small
	This Supplemental Material provides technical derivations supporting the main Letter: local bond compression and elementary finite-ring trial states (Sec.~\ref{sec:S1}), branchwise stabilizer-rank preservation, Steane distillation, and column conditioning (Sec.~\ref{sec:S2}), the low-energy spectral counterexample, block-tiling convexity, and explicit rational rate certificate (Sec.~\ref{sec:S3}), and two-setting finite-ring rank witnesses including the sharp two-stabilizer bound (Sec.~\ref{sec:S4}). Equations, appendices, and references cited without an S prefix refer to the main Letter and its End Matter.
	\end{minipage}
\end{center}
\vspace{8pt}

\section{Local bond compression and elementary finite-ring trial states}
\label{sec:S1}

To see why Theorem~1 must pair neighboring spins rather than distilling single sites directly, consider the single-spin reduced state $\rho_i=\frac{1}{2}(I+\ev{X_i}X_i+\ev{Y_i}Y_i+\ev{Z_i}Z_i)$ of the critical Ising ring $H_N(J,J)$ in Eq.~\eqref{Ham}. In its real, spin-flip-symmetric ground state, real amplitudes force $\ev{Y_i}=0$ and global $\mathbb{Z}_2$ parity $X^{\otimes N}$ forces $\ev{Z_i}=0$, while $\ev{X_i}\to 2/\pi$. Every single-spin marginal therefore has Bloch vector $(\ev{X_i},\ev{Y_i},\ev{Z_i})\to(2/\pi,0,0)$, which lies strictly inside the single-qubit stabilizer octahedron $|\ev{X}|+|\ev{Y}|+|\ev{Z}|\le 1$ and carries no single-site magic on its own. Returning to the Letter's chain-averaged plane $(x,z)=\bigl(N^{-1}\sum_{i=1}^N\ev{X_i}, N^{-1} \sum_{i=1}^N\ev{Z_i Z_{i+1}}\bigr)$, the non-Clifford excess over the stabilizer diamond $\dd=\{(x,z):|x|+|z|\le 1\}$ comes instead from the nearest-neighbor bond correlations $\ev{Z_iZ_{i+1}}\to 2/\pi$, which push $(x,z)\to(2/\pi,2/\pi)$ outside $\dd$. Converting this bond-level excess into single-site magic is exactly the purpose of the local CNOT step in Theorem~1. Below, we give its two-spin decoding interpretation (Sec.~\ref{subsec:S1_1}), followed by the elementary finite-ring trial states cited in the Letter (Secs.~\ref{subsec:S1_2}--\ref{subsec:S1_3}).

\subsection{Decoding a bond with a neighboring reference spin}
\label{subsec:S1_1}
Fix an oriented bond $(i,j)$ with $j=i+1$. Suppose one measures the neighboring spin $j$ in the $Z$ basis, flips spin $i$ by $X_i$ whenever the outcome is $Z_j=-1$, and then discards both spin $j$ and the measurement record. We write $P_\pm=(I\pm Z_j)/2$ for the $Z_j$ projectors and note that $X_i X_i X_i = X_i$ whereas $X_i Z_i X_i = -Z_i$. In the Heisenberg picture, this operation thus maps the single-site Pauli operators of the retained spin $i$ according to
\begin{equation}\label{eq:S_channel}
\begin{aligned}
 X_i &\longmapsto P_+ X_i P_+ + P_- (X_i X_i X_i) P_- = (P_+ + P_-)X_i = X_i ~, \\
 Z_i &\longmapsto P_+ Z_i P_+ + P_- (X_i Z_i X_i) P_- = (P_+ - P_-)Z_i = Z_i Z_j ~.
\end{aligned}
\end{equation}
Equivalently, applying a Clifford controlled-NOT gate $\mathrm{CNOT}_{j\to i}$ (control $j$, target $i$, which conjugates $X_i\mapsto X_i$ and $Z_i\mapsto Z_i Z_j$) and tracing out spin $j$ implements the exact same reduced channel on spin $i$~\cite{Bravyi2019}. Under Eq.~\eqref{eq:S_channel}, the critical ground state's bare one-spin Bloch vector $(2/\pi,0,0)$ is converted into $(2/\pi,0,2/\pi)$, whose coordinate sum $\ev{X_i+Z_i}=4/\pi\simeq 1.2732$ exceeds the single-qubit stabilizer ceiling $\ev{X_i+Z_i}\le 1$. This local CNOT step thus exposes intersite bond magic on a single qubit for the proof of Theorem~1. Experimentally, by contrast, measuring $(x,z)$ requires no two-qubit gates, only separate site-resolved $X^{\otimes N}$ and $Z^{\otimes N}$ readouts on repeated preparations.

\subsection{Product-state ceiling and single-flip superposition}
\label{subsec:S1_2}
To verify the separable ceiling $x+z\le 5/4$, consider first a pure or mixed product state $\bigotimes_{i=1}^N \rho_i$ with local expectations $a_i=\ev{X_i}$ and $b_i=\ev{Z_i}$ ($b_{N+1}=b_1$). Because each single-spin Bloch vector satisfies $a_i^2+b_i^2\le 1$ while $b_i b_{i+1}\le (b_i^2+b_{i+1}^2)/2$, summing around the ring gives
\begin{equation}\label{eq:S_product}
 x+z = \frac{1}{N}\sum_{i=1}^N (a_i + b_i b_{i+1})
 \le \frac{1}{N}\sum_{i=1}^N (a_i + b_i^2)
 \le \frac{1}{N}\sum_{i=1}^N (1 + a_i - a_i^2)
 = \frac{5}{4} - \frac{1}{N}\sum_{i=1}^N \left(a_i - \frac{1}{2}\right)^2 \le \frac{5}{4} ~.
\end{equation}
By linearity of $(x,z)$ in the density operator, Eq.~\eqref{eq:S_product} extends to all separable mixtures~\cite{Dowling2004}. Equality holds when $a_i=1/2$ and $b_i=\sqrt{3}/2$ at every site, attained by $\ket{\theta}^{\otimes N}$ with $\ket{\theta}=\cos(\pi/12)\ket{0}+\sin(\pi/12)\ket{1}$, which yields $(x,z)=(1/2,3/4)$. At criticality, the minimum energy per spin over stabilizer mixtures, separable states, and unrestricted states therefore approaches $-J$, $-5J/4$, and $-4J/\pi$, respectively~\cite{Macedo2026,Dowling2004,Pfeuty1970}. By breaking $\mathbb{Z}_2$ parity ($\ev{Z_i}=\sqrt{3}/2$), an unentangled product state captures $(5/4-1)/(4/\pi-1)\simeq 91.5\%$ of the critical energy gain beyond $\dd$ despite vanishing ground-state overlap, yet its computational-basis expansion still spans $2^N$ stabilizers, and requires $2^{\Omega(N)}$ rank whenever $\al>0$.

In Eq.~\eqref{flip} ($N\ge 4$ even), $\ket{\psi_N}=\bigl(\ket{\mathbf{0}} + N^{-1/2}\sum_{j=1}^N X_j\ket{\mathbf{0}}\bigr)/\sqrt{2}$ superposes $N+1$ mutually orthonormal computational-basis states ($\ket{\mathbf{0}}=\ket{0}^{\otimes N}$), so $\braket{\psi_N}{\psi_N}=1$. Under $X_i$, only the $\ket{\mathbf{0}}$--$X_i\ket{\mathbf{0}}$ cross term survives because $X_j X_i X_k\ket{\mathbf{0}}$ has odd Hamming weight ($1$ or $3$), giving $x=\ev{X_i}=1/\sqrt{N}$. Under $Z_i Z_{i+1}$, $\ket{\mathbf{0}}$ has eigenvalue $+1$ while $X_j\ket{\mathbf{0}}$ has eigenvalue $-1$ for $j\in\{i,i+1\}$ ($2$ terms) and $+1$ otherwise ($N-2$ terms), giving $z=\ev{Z_i Z_{i+1}}=\frac{1}{2}[1+(N-4)/N]=1-2/N$. Thus, the state escapes $\dd$ for every even $N\ge 6$, and lands on $(1/2,1/2)\in\partial\dd$ at $N=4$.

\subsection{Exact three-stabilizer realization of the diamond \texorpdfstring{$\dd$}{D}}
\label{subsec:S1_3}
Section~\ref{subsec:S1_2} examined trial states outside $\dd$, and we now turn to the inside of $\dd$ ($|x|+|z|\le 1$), where a single stabilizer domain state ($r=1$) can reproduce a general target $(x,z)$ only up to $O(1/N)$ lattice-rounding and domain-wall errors (Appendix~B). This error can be completely eliminated by a coherent superposition of at most three product stabilizer states ($r\le 3$), which realizes every $(x,z)\in\dd$ exactly on any even ring $N\ge 4$. Geometrically, any $(x,z)\in\dd$ is a convex combination of $(\pm 1,0)$ and one vertical vertex $(0,\pm 1)$ with weights $(1-a\pm x)/2$ and $a\equiv|z|\in[0,1-|x|]$, attained respectively by $\ket{+}^{\otimes N}$, $\ket{-}^{\otimes N}$, and $\ket{b_z}$ ($\ket{0}^{\otimes N}$ for $z\ge 0$, or the N\'eel state $\ket{01}^{\otimes(N/2)}$ for $z<0$). To upgrade this convex mixture into a single pure superposition with the same $(x,z)$, all cross terms of $O\in\{I,X_i,Z_i Z_{i+1}\}$ must vanish. For even $N\ge 4$, $\ket{+}^{\otimes N}$ and $\ket{-}^{\otimes N}$ differ on every spin, so $\matel{+^{\otimes N}}{O}{-^{\otimes N}}=0$. Moreover, $\ket{\pm}^{\otimes N}$ and $\ket{b_z}$ have real computational-basis amplitudes while each $O$ is real symmetric, so attaching a phase $i$ to $\ket{b_z}$ cancels every remaining cross contribution, $2\operatorname{Re}[i\matel{\pm^{\otimes N}}{O}{b_z}]=0$. We therefore define
\begin{equation}\label{eq:S_diamond_three}
 \ket{\chi_N(x,z)} = \sqrt{\frac{1-a+x}{2}}\,\ket{+}^{\otimes N} + \sqrt{\frac{1-a-x}{2}}\,\ket{-}^{\otimes N} + i\sqrt{a}\,\ket{b_z},
\end{equation}
for which only the three diagonal terms survive, yielding $\braket{\chi_N(x,z)}{\chi_N(x,z)}=\frac{1-a+x}{2}+\frac{1-a-x}{2}+a=1$, magnetization $\frac{1-a+x}{2}-\frac{1-a-x}{2}+0=x$, and bond average $0+0+a\operatorname{sgn}(z)=z$.

\section{Branchwise symmetrization, Steane distillation, and column conditioning}
\label{sec:S2}

\subsection{Preserving branchwise stabilizer rank across mixed-state symmetrization}
\label{subsec:S2_1}

The stabilizer rank is defined on pure states; however, partial traces and classical randomization produce mixed states, so we must verify that Theorem~1's reduction keeps every pure branch at rank at most $r$ (and at most $r^B$ across $B$ copies). Start from a pure $N$-spin state $\ket{\psi}$ with $\chi(\psi)\le r$ whose selected matching of $m=N/2$ disjoint neighbor pairs $\{(i_1,i_1+1),\dots,(i_m,i_m+1)\}$ satisfies $\bar{s}\equiv m^{-1}\sum_{q=1}^m\ev{X_{i_q}+Z_{i_q}Z_{i_q+1}}\ge 1+\delta$. To transfer these pair scores onto $m$ single spins via Eq.~\eqref{eq:S_channel}, we apply the parallel Clifford layer $\bigotimes_{q=1}^m \mathrm{CNOT}_{i_q+1\to i_q}$, which preserves rank $\le r$, and trace out the $m$ control spins $\{i_q+1\}$. Physically, this partial trace is identical to measuring $\{i_q+1\}$ in the computational $Z$ basis $\{\ket{z}\bra{z}:z\in\{0,1\}^m\}$ and forgetting the outcome $z$. Because projecting any stabilizer vector onto a computational-basis state $\ket{z}$ on $m$ qubits yields either zero or an unnormalized stabilizer vector on the $m$ retained target qubits, the resulting reduced $m$-qubit state, denoted by $\rho_{\mathrm{ret}}$, is a convex mixture of normalized pure branches, each of stabilizer rank at most $r$.

At this stage, the $m$ retained spins only satisfy the spatial average $\bar{s}\ge 1+\delta$, with individual marginals still site-dependent and asymmetric. To bring every retained spin to the exact same single-qubit marginal $\omega(u_0)=[I+u_0(X+Z)]/2$ at $u_0=(1+\delta)/2>1/2$ without inflating branchwise rank, we apply three classical randomizations to $\rho_{\mathrm{ret}}$ and forget the classical random choices~\cite{Reichardt2005}:
\begin{enumerate}
 \item \emph{Site permutation:} Apply a uniformly random permutation $\pi\in S_m$ of the $m$ retained qubits. Since qubit swaps are Clifford operations, every pure branch keeps rank $\le r$, while every single-site marginal now has $\ev{X+Z}=\bar{s}\ge 1+\delta$.
 \item \emph{Independent Hadamard twirling:} On each of the $m$ qubits independently, apply $I$ or the Clifford Hadamard gate $H$ ($X\leftrightarrow Z$, $Y\mapsto -Y$) with probability $1/2$. On each single-site marginal this cancels $\ev{Y}$ and equalizes $\ev{X}$ and $\ev{Z}$ to $\bar{u}=\bar{s}/2\ge u_0$, yielding $\omega(\bar{u})$, while preserving rank $\le r$ on every refined pure branch.
 \item \emph{Depolarizing dilution:} With probability $1-u_0/\bar{u}\in[0,1)$, replace the $m$-qubit register by the maximally mixed state $I/2^m = 2^{-m}\sum_{z\in\{0,1\}^m}\ket{z}\bra{z}$, an explicit uniform mixture of rank-$1$ computational-basis stabilizers.
\end{enumerate}
Denote the resulting $m$-qubit mixed state by $\sigma$ (as in the Proof of Theorem~1). Every single-site marginal of $\sigma$ equals $\omega(u_0)$, yet $\sigma$ remains a convex mixture of pure $m$-qubit states of rank at most $r$. Finally, we stack $B$ independent preparations to track rank across the $B$-copy column distillation of Secs.~\ref{subsec:S2_2}--\ref{subsec:S2_3}. This operation gives $\sigma^{\otimes B}$ whose refined tensor-product pure branches each have stabilizer rank at most $r^B$ by submultiplicativity of $\chi$. Applying column-wise Clifford gates, postselecting on Pauli parity projectors (which map stabilizer vectors to stabilizer vectors or zero), and tracing out rejected blocks or non-output code qubits (again equivalent to forgotten $Z$-basis projections) preserve $\chi(v)\le r^B$ on every surviving pure branch $v$ conditioned on any realization of the distillation pass/fail records.

\subsection{Single-column Steane distillation map [Eq.~(9)]}
\label{subsec:S2_2}
The $m$ qubits within a single copy of $\sigma$ remain correlated along the chain, so applying a $7$-qubit distillation code horizontally across seven sites of one chain would fail to see a product input. Stacking $\sigma^{\otimes B}$ instead provides $m$ vertical columns, each with exact product marginal $\omega(u_0)^{\otimes B}$. To derive the single-round acceptance probability $s(u)$ and output polarization $g(u)$ in Eq.~\eqref{steane} on one $7$-qubit column block, let $C\subset\mathbb{F}_2^7$ be the $[7,3,4]$ simplex code (the $3$-dimensional row space of the $3\times 7$ binary matrix whose columns are the seven nonzero triples in $\mathbb{F}_2^3$). These seven nonzero codewords (vectors in $C$) all have Hamming weight $4$, and any two distinct nonzero codewords overlap on two coordinates. Reichardt's $7$-to-$1$ Steane-code projector and decoded logical operators~\cite{Reichardt2005} take the form
\begin{equation}\label{eq:S_steane_proj}
 \Pi = 2^{-6}\sum_{a,b\in C} X^a Z^b ~,~
 \overline{X} = X^{\otimes 7} ~,~ \overline{Z} = Z^{\otimes 7} ~.
\end{equation}
On $\omega(u)^{\otimes 7}$, each qubit satisfies $\Tr[I\omega(u)]=1$, $\Tr[X\omega(u)]=\Tr[Z\omega(u)]=u$, and $\Tr[Y\omega(u)]=0$, so any summand in Eq.~\eqref{eq:S_steane_proj} where $a$ and $b$ overlap on some site (producing $\pm iY$) has zero expectation. In $\Pi$, disjointness of $a,b\in C$ forces $a=0$ or $b=0$ because distinct nonzero codewords intersect in two coordinates. Counting $(a,b)=(0,0)$ plus the $7+7$ weight-$4$ terms with $a=0$ or $b=0$ yields the acceptance probability
\begin{equation}\label{eq:S_steane_accept}
 s(u) = \Tr\bigl[\Pi\,\omega(u)^{\otimes 7}\bigr] = \frac{1 + 14u^4}{64} ~.
\end{equation}
Next, in $\overline{X}\Pi = 2^{-6}\sum_{a,b\in C} X^{\mathbf{1}\oplus a}Z^b$ (with $\mathbf{1}=1^7$), the absence of $Y$ factors requires $\mathrm{supp}(b)\subseteq\mathrm{supp}(a)$, so the disjoint $X$ and $Z$ factors contribute $u^{7-|a|+|b|}$. When $a=0$ only $b=0$ qualifies ($u^7$), whereas for each of the $7$ nonzero codewords $a\in C$ ($|a|=4$) only $b=0$ and $b=a$ qualify, contributing $u^3$ and $u^7$, respectively. By $X\leftrightarrow Z$ symmetry, $\overline{Z}\Pi$ has the same expectation as $\overline{X}\Pi$, while every term of $\overline{Y}\Pi$ ($\overline{Y}=i\overline{X}\overline{Z}=-Y^{\otimes 7}$) carries an odd number $7-|a\cup b|\in\{1,3,7\}$ of $Y$ factors and vanishes:
\begin{equation}\label{eq:S_steane_logical}
 \Tr\bigl[\overline{X}\Pi \omega(u)^{\otimes 7}\bigr] = \Tr\bigl[\overline{Z}\Pi \omega(u)^{\otimes 7}\bigr] = \frac{7u^3 + 8u^7}{64} ~,~ \Tr\bigl[\overline{Y}\Pi \omega(u)^{\otimes 7}\bigr] = 0 ~.
\end{equation}
Dividing Eq.~\eqref{eq:S_steane_logical} by $s(u)$ in Eq.~\eqref{eq:S_steane_accept} leaves the decoded output in $\omega(g(u))$ with $g(u)=u^3(7+8u^4)/(1+14u^4)$, establishing Eq.~\eqref{steane}. To verify strict purification on $(1/2,1/\sqrt{2})$, subtracting $u$ from $g(u)$ and factoring gives
\begin{equation}\label{eq:S_fixed_point}
 g(u) - u = \frac{u(4u^2-1)(1-2u^2)(1-u^2)}{1+14u^4} > 0 \qquad \left(\frac{1}{2} < u < \frac{1}{\sqrt{2}}\right) ~,
\end{equation}
where every factor in the numerator is positive on $(1/2,1/\sqrt{2})$. Since $\omega(g(u))$ is a valid qubit state, its Bloch length satisfies $\sqrt{2}\,g(u)\le 1$, so $u_{j+1}=g(u_j)$ increases strictly from $u_0>1/2$ toward the unique fixed point $1/\sqrt{2}$ in $(1/2,1/\sqrt{2}]$.

\subsection{Column conditioning, surviving fraction \texorpdfstring{$f_d$}{f\_d}, and Eqs.~(10)--(11)}
\label{subsec:S2_3}
Although individual columns of $\sigma^{\otimes B}$ have product marginals $\omega(u_0)^{\otimes B}$, horizontal correlations across columns could in principle correlate surviving outputs once distillation outcomes are conditioned upon. We therefore isolate what depends solely on a single column's record. In each column $i\in\{1,\dots,m\}$, grouping surviving qubits into disjoint blocks of seven across $d$ rounds depends only on column $i$'s own pass/fail history $S_i$. For each realization $\tau_i$ of $S_i$, write $\mathcal{D}_{i,\tau_i}$ for the corresponding completely positive trace-nonincreasing channel on column $i$ (mapping into the $K_i(\tau_i)$-qubit output space). Now, $\sum_{\tau_j}\mathcal{D}_{j,\tau_j}$ is trace-preserving on every other column $j\neq i$, so summing the joint unnormalized post-distillation state over $\tau_{-i}=(\tau_j)_{j\neq i}$ and tracing out all columns $j\neq i$ yields
\begin{equation}\label{eq:S_column_marg}
 \sum_{\tau_{-i}} \Tr_{-i}\!\left[\left(\bigotimes_{j=1}^m \mathcal{D}_{j,\tau_j}\right)(\sigma^{\otimes B})\right] = \mathcal{D}_{i,\tau_i}\!\left(\Tr_{-i}[\sigma^{\otimes B}]\right) = \mathcal{D}_{i,\tau_i}\!\left(\omega(u_0)^{\otimes B}\right) ~.
\end{equation}
Equation~\eqref{eq:S_column_marg} shows that when one conditions \emph{solely} on $S_i=\tau_i$ (ignoring $S_{-i}$), column $i$ behaves exactly as if its input had been the i.i.d.\ state $\omega(u_0)^{\otimes B}$: disjoint ancestor trees of size $7^d$ never interact, so the $K_i(\tau_i)$ surviving qubits in column $i$ are mutually independent copies of $\omega(u_d)$. Writing $B_j$ for the number of surviving qubits in column $i$ after $j$ rounds ($B_0=B$), round $j+1$ tests $\lfloor B_j/7\rfloor$ blocks and discards at most six remainder qubits, so $\E[B_{j+1}]=s(u_j)\E[\lfloor B_j/7\rfloor]=(s(u_j)/7)\E[B_j]-O(1)$. Iterating $d$ fixed rounds gives $\E[K_i]/B=\E[B_d]/B\to f_d\equiv\prod_{j=0}^{d-1}[s(u_j)/7]>0$ as $B\to\infty$, and summing over all $m=N/2$ columns gives $\bar{K}/B\equiv \E[K]/B \to (N/2)f_d$.

After the $d$ distillation rounds, rotating the $(X+Z)/\sqrt{2}$ eigenbasis onto $\{\ket{T},Z\ket{T}\}$ by a single-qubit Clifford gate and measuring all $K=\sum_{i=1}^m K_i$ surviving qubits defines column outcomes $Y_i$ and the full outcome $Y=(Y_1,\dots,Y_m)$ alongside the joint pass/fail record $S=(S_1,\dots,S_m)$. To tie the stabilizer rank $r$ to $\al$, Eq.~\eqref{entropy} combines a joint-record lower bound with a single-column upper bound on the conditional Shannon entropy $\HH(Y\mid S)$. Conditioned on any full record $S=\tau$, every pure branch $v$ of the rotated $K(\tau)$-qubit state still satisfies $\chi(v)\le r^B$ (Sec.~\ref{subsec:S2_1}). Consequently, for any outcome $y\in\{0,1\}^{K(\tau)}$ (projector $Z^y\ket{T}^{\otimes K(\tau)}$), applying Eq.~\eqref{uncond_overlap} to the Clifford-flipped vector $Z^y v$ gives $|\matel{T^{\otimes K(\tau)}}{Z^y}{v}|^2\le \chi(Z^y v)\,2^{-\al K(\tau)}\le r^B 2^{-\al K(\tau)}$. Convex mixing preserves $\Pr(Y=y\mid S=\tau)\le r^B 2^{-\al K(\tau)}$ (trivially $1\le r^B$ when $K(\tau)=0$), and averaging $-\log_2\Pr(Y\mid S)$ yields $\HH(Y\mid S)\ge \al\bar{K}-B\log_2 r$. For the upper bound, subadditivity across columns followed by dropping $S_{-i}$ reduces the conditioning to one column at a time:
\begin{equation}\label{eq:S_entropy_upper}
 \HH(Y\mid S) \le \sum_{i=1}^m \HH(Y_i\mid S) \le \sum_{i=1}^m \HH(Y_i\mid S_i) = \bar{K}\,h_2(q_d) ~,
\end{equation}
where $q_d=(1-\sqrt{2}\,u_d)/2$ and $h_2(q)=-q\log_2 q-(1-q)\log_2(1-q)$. Notably, the middle inequality in Eq.~\eqref{eq:S_entropy_upper} is generally strict because cross-column correlations in $\sigma$ couple $Y_i$ to $S_{-i}$. For example, one can start from the $N=4$ critical ground state, which has maximum $\widehat{w}_4$ eigenvalue $g_4=[2\sin(\pi/8)]^{-1}$, and compress bonds $(1,2)$ and $(3,4)$ onto spins $1$ and $3$. This retained pair is already permutation-symmetric, so the Sec.~\ref{subsec:S2_1} symmetrization to $u_0=3/5$ reduces to independent local Hadamard twirls followed by $I/4$ dilution with probability $1-6/(5g_4)$. Across $B=7$ copies ($d=1$), letting $A$ and $B'$ denote acceptance of columns $1$ and $2$ and $E$ the error outcome $Z\ket{T}$ on column $1$, exact Born probabilities give
\begin{equation}\label{eq:S_four_spin_test}
 \Pr(E\mid A) = q_1 \simeq 0.064 ~,~ \Pr(E\mid A\cap B') \simeq 0.051 \neq q_1 ~.
\end{equation}
Thus, under the joint record $S$ (such as $A\cap B'$), column~$1$'s output departs from $\omega(u_1)$, so $\HH(Y_i\mid S)$ cannot be evaluated directly from the single-column map. Dropping the other columns' records $S_{-i}$ (passing from $A\cap B'$ back to $A$) via $\HH(Y_i\mid S)\le\HH(Y_i\mid S_i)$ restores the single-column marginal of Eq.~\eqref{eq:S_column_marg}, yielding the upper bound $\bar{K}h_2(q_d)$ in Eq.~\eqref{entropy}. Finally, dividing Eq.~\eqref{entropy} by $BN$ and taking $B\to\infty$ with $\bar{K}/B\to (N/2)f_d$ establishes Eq.~\eqref{price}.

\section{Low-energy spectral weight, block convexity, and conditional scale}
\label{sec:S3}

\subsection{Identical mean readouts with opposite low-energy spectral weights}
\label{subsec:S3_1}
Theorem~1 constrains only the mean readouts $(x,z)$, and hence the mean critical energy per spin $e=-J\ev{\wh}$. Before turning to Theorem~2, we show on any even ring $N\ge 4$ why fixing $(x,z)$ leaves unconstrained the low-energy measurement probability $\ev{P_N(w)}$ of Theorem~2, where $P_N(w)$ projects onto the eigenspace $\wh\ge w$ ($e\le -Jw$). Let $\ket{\Omega}$ be a normalized real eigenvector of $\wh=N^{-1}\sum_{i=1}^N(X_i+Z_i Z_{i+1})$ for its largest eigenvalue $g_N=2/[N\sin(\pi/(2N))]\to 4/\pi$. On an even ring, the real orthogonal Pauli string
\begin{equation}\label{eq:S_chiral_U}
 U = \left(\prod_{i=1}^N Z_i\right)\left(\prod_{i\text{ even}} X_i\right)
\end{equation}
anticommutes with every $X_i$ (via $Z_i$) and with every bond $Z_i Z_{i+1}$, since each bond has exactly one even endpoint. Hence $U\wh U^\dagger = -\wh$, so $U\ket{\Omega}$ is an eigenvector of $\wh$ with eigenvalue $-g_N$. We compare the two normalized pure states
\begin{equation}\label{eq:S_phi_psi}
 \ket{\Phi} = \frac{\ket{\Omega} + i U\ket{\Omega}}{\sqrt{2}} ~,~
 \ket{\Psi} = \left(\frac{\ket{0}+i\ket{1}}{\sqrt{2}}\right)^{\!\otimes N} ~.
\end{equation}

Now, both states sit at the origin $(x,z)=(0,0)$ of $\dd$. In $\ket{\Phi}$, the relative phase $i$ cancels the cross term of every real symmetric observable, while $\ket{\Omega}$ and $U\ket{\Omega}$ have opposite expectations under $X_i$ and $Z_i Z_{i+1}$, giving $x=z=0$. In the $Y$-polarized product state $\ket{\Psi}$, both $\ev{X_i}$ and $\ev{Z_i Z_{i+1}}$ vanish site by site, likewise giving $x=z=0$. Yet for any fixed $1<w<4/\pi$, all sufficiently large even $N$ satisfy $g_N>w$, which places $\ket{\Omega}$ inside the range of $P_N(w)$ and $U\ket{\Omega}$ orthogonal to it, yielding $\ev{P_N(w)}_\Phi=1/2$.

In $\ket{\Psi}$, by contrast, expanding $\wh^2$ leaves only the $2N$ squared Pauli terms $X_i^2=I$ and $(Z_i Z_{i+1})^2=I$. Indeed, distinct field terms $X_i X_j$ and distinct bond products factorize to zero on $N\ge 4$, whereas mixed anticommutators $X_i(Z_j Z_{j+1})+(Z_j Z_{j+1})X_i$ vanish when $i\in\{j,j+1\}$ and factorize on disjoint sites otherwise. Consequently, $\ev{\wh^2}_\Psi = 2/N$, and applying Markov's inequality to $\wh^2\ge w^2 P_N(w)$ gives the contrast
\begin{equation}\label{eq:S_spectral_gap}
 \ev{P_N(w)}_\Phi = \frac{1}{2} ~,~
 \ev{P_N(w)}_\Psi \le \frac{2}{N w^2} ~.
\end{equation}
Mean expectations alone therefore cannot detect low-energy weight, motivating Theorem~2's direct comparison of the minimum stabilizer ranks $D_N(w)$ and $Q_N(w,p)$ under $\ev{\wh}\ge w$ and $\ev{P_N(w)}\ge p$.

\subsection{Block-tiling limit, convexity, and interior continuity of \texorpdfstring{$R(w)$}{R(w)}}
\label{subsec:S3_2}
Theorem~2 and Appendix~C require that the asymptotic log-rank rate $R(w)=\lim_{N\to\infty}N^{-1}\log_2 D_N(w)$ exists on $[1,4/\pi)$, is nondecreasing and convex there, and is hence continuous on $(1,4/\pi)$. For $1\le u < 4/\pi$, denote by $L(u)=\liminf_{N\to\infty} N^{-1}\log_2 D_N(u)$ and $V(u)=\limsup_{N\to\infty} N^{-1}\log_2 D_N(u)$ the lower and upper rates over even $N\to\infty$, both bounded in $[0,1]$ since $1\le D_N(u)\le 2^N$. All four properties follow at once once we show that for any $1\le w < 4/\pi$, any scores $1\le u_1,\dots,u_m < 4/\pi$, and weights $\lambda_r\ge 0$ summing to $1$,
\begin{equation}\label{eq:S_block_convex}
 V(w) \le \sum_{r=1}^m \lambda_r L(u_r) \qquad\text{whenever}\qquad \sum_{r=1}^m \lambda_r u_r \ge w ~.
\end{equation}

Assume first the strict inequality $\sum_{r=1}^m \lambda_r u_r \ge w + 2\eta$ with $\eta>0$. Given $\epsilon>0$, for each $r$ choose an even ring size $\ell_r > 2/\eta$ from a realizing subsequence for $L(u_r)$ together with a normalized $\ell_r$-spin pure state $\ket{\phi_r}$ obeying $\ev{\widehat{w}_{\ell_r}}_{\phi_r}\ge u_r$ and $\ell_r^{-1}\log_2\chi(\phi_r)\le L(u_r)+\epsilon$. On any large even $N$-spin ring, tile $\lfloor\lambda_r N/\ell_r\rfloor$ contiguous open segments in state $\ket{\phi_r}$ for each $r=1,\dots,m$ and pad the remaining $N-\sum_r \ell_r\lfloor\lambda_r N/\ell_r\rfloor < \sum_r \ell_r$ sites with $\ket{+}$. Replacing each periodic $\ell_r$-block's wrap-around bond $Z_{\ell_r}Z_1$ by an inter-block bond lowers its contribution to $N\wh$ by at most $2$ (from at least $\ell_r u_r$ to at least $\ell_r u_r - 2$), while each padded site and its outgoing bond contribute at least $-2$. The tiled pure state $\ket{\Psi_N}$ therefore achieves mean score
\begin{equation}\label{eq:S_tiling_score}
 \ev{\wh}_{\Psi_N}
 \ge \frac{1}{N}\sum_{r=1}^m \left\lfloor\frac{\lambda_r N}{\ell_r}\right\rfloor (\ell_r u_r - 2) - O\!\left(\frac{\sum_r \ell_r}{N}\right)
 = \sum_{r=1}^m \lambda_r\!\left(u_r - \frac{2}{\ell_r}\right) - O \left(\frac{1}{N}\right)
 \ge w + \eta - O \left(\frac{1}{N}\right) ~,
\end{equation}
which exceeds $w$ for all sufficiently large even $N$. Meanwhile, by submultiplicativity of $\chi$ across tensor products (with $\chi(\ket{+})=1$), its log-rank per spin satisfies $N^{-1}\log_2\chi(\Psi_N)\le N^{-1}\sum_r\lfloor\lambda_r N/\ell_r\rfloor\ell_r[L(u_r)+\epsilon]\le \sum_r\lambda_r L(u_r)+\epsilon$. Sending $N\to\infty$ at fixed $\{\ell_r\}$ and then $\epsilon\to 0^+$ proves Eq.~\eqref{eq:S_block_convex} under strict inequality.

To extend Eq.~\eqref{eq:S_block_convex} to the boundary case $\sum_{r=1}^m\lambda_r u_r = w < 4/\pi$, pick an interior point $u_*\in(w,4/\pi)$. For any $\theta\in(0,1)$, shifting to the weights $(1-\theta)\lambda_r$ and $\theta$ raises the weighted mean to $(1-\theta)w+\theta u_* > w$. The strict case then gives $V(w)\le (1-\theta)\sum_{r=1}^m\lambda_r L(u_r)+\theta L(u_*)$, and sending $\theta\to 0^+$ (using $L(u_*)\le 1$) establishes Eq.~\eqref{eq:S_block_convex} in full. Setting $m=1$ with $u_1=w$ gives $V(w)\le L(w)$, proving existence of $R(w)\equiv\lim_{N\to\infty} N^{-1}\log_2 D_N(w)$ on $[1,4/\pi)$, while $m=1$ with $u_1\ge w$ gives $R(w)\le R(u_1)$ (monotonicity). Finally, setting $m=2$ proves convexity of $R(w)$ on $[1,4/\pi)$ and hence continuity on $(1,4/\pi)$.

\subsection{Explicit conditional rate scale}
\label{subsec:S3_3}
Equation~\eqref{price} directly lower-bounds the rate $R(w)$ of Sec.~\ref{subsec:S3_2} via $R(w)\ge (f_d/2)[\al - h_2(q_d)]$ at $u_0=w/2$ for every $d\ge 1$. To certify an explicit positive value without floating-point approximations, fix $w=1.1$, so $u_0=11/20$ in Eq.~\eqref{steane}. Because the numerator and denominator of $g(u)$ increase separately for $u>0$, outward-rounded rational interval arithmetic bounds each distillation round rigorously; iterating $g(u)$ and $s(u)/7$ for $d=29$ rounds yields $q_{29}=(1-\sqrt{2}\,u_{29})/2 < 1/6400$ and surviving fraction $f_{29} > 10^{-60}$. Moreover, $-(1-q)\ln(1-q)\le q$ implies $h_2(q)\le q\log_2(e/q)$, which increases strictly on $(0,1)$ (its derivative in $\ln 2$ units is $-\ln q > 0$). Since $6400e < 19200 < 2^{15}$, evaluating at $q_{29}<1/6400$ gives $h_2(q_{29}) < 15/6400$. Conditional on $\al\ge 1/384$ from Ref.~\cite{Liu2026} (which assumes Theorem~A of Ref.~\cite{OpenAI2026}; see also Refs.~\cite{Lu2026,Labib2026}), Eq.~\eqref{price} certifies
\begin{equation}\label{eq:S_cond_scale}
 \frac{\log_2 r}{N} \ge \frac{f_{29}}{2}\bigl[\al - h_2(q_{29})\bigr]
 > \frac{10^{-60}}{2}\left(\frac{1}{384} - \frac{15}{6400}\right)
 = \frac{10^{-60}}{7680} > 10^{-64} ~.
\end{equation}
This rational certificate confirms $(\log_2 r)/N > 10^{-64}$ for every even $N$ at $w=1.1$, and hence $R(1.1)>10^{-64}$, without optimizing the distillation schedule.

\section{Finite-ring rank witnesses from two Pauli settings}
\label{sec:S4}

\subsection{Elementary \texorpdfstring{$2^r-1$}{2\textasciicircum r - 1} recurrence and two-setting sampling confidence}
\label{subsec:S4_1}
To make the elementary bound $\xi(\psi)\le 2^r-1$ in Appendix~D self-contained, recall the stabilizer $\ell_1$-norm $\|v\|_*\equiv\sqrt{\xi(v)}=\min\bigl\{\sum_j |c_j| : v=\sum_j c_j\ket{s_j}\bigr\}$ over normalized stabilizer states $\ket{s_j}$, and let $F_r\equiv\sup_{0\neq\chi(v)\le r}\xi(v)/\|v\|^2$ ($F_0=0$, $F_1=1$). For any vector $v$ spanned by $r\ge 1$ stabilizer rays, choose one ray $\ket{s_1}$ with signed $N$-qubit Pauli stabilizer group $H_{s_1}$ ($|H_{s_1}|=2^N$) and projector $P_1=\ket{s_1}\bra{s_1}=\E_{g\in H_{s_1}}g$. For each $g\in H_{s_1}$, the projector $Q_g=(I-g)/2$ annihilates $\ket{s_1}$ and maps every remaining stabilizer term to zero or another stabilizer vector, so $\chi(Q_g v)\le r-1$ and $\|Q_g v\|_*\le\sqrt{F_{r-1}}\,\|Q_g v\|$. Because $\E_{g\in H_{s_1}}Q_g=(I-P_1)/2$ and $Q_g^2=Q_g$, we have
\begin{equation}\label{eq:S_one_ray_id}
 v = P_1 v + 2\E_{g\in H_{s_1}} Q_g v,\qquad
 2\E_{g\in H_{s_1}}\|Q_g v\|^2 = \matel{v}{(I-P_1)}{v} = \|(I-P_1)v\|^2 .
\end{equation}
Applying the triangle inequality for $\|\cdot\|_*$ to Eq.~\eqref{eq:S_one_ray_id} (with $\|P_1 v\|_*=\|P_1 v\|$), followed by $\E\|Q_g v\|\le(\E\|Q_g v\|^2)^{1/2}$ and Cauchy--Schwarz with $\|P_1 v\|^2+\|(I-P_1)v\|^2=\|v\|^2$, yields
\begin{equation}\label{eq:S_one_ray_cs}
 \|v\|_*
 \le \|P_1 v\| + 2\sqrt{F_{r-1}}\,\E_{g\in H_{s_1}}\|Q_g v\|
 \le \|P_1 v\| + \sqrt{2 F_{r-1}}\,\|(I-P_1)v\|
 \le \sqrt{1 + 2 F_{r-1}}\,\|v\| .
\end{equation}
Squaring gives $F_r\le 1+2F_{r-1}$ and hence $F_r\le 2^r-1$ by induction, proving $\xi(\psi)\le 2^r-1$ for all unit vectors with $\chi(\psi)\le r$ (and thus $\matel{\psi}{A}{\psi}\le(2^r-1)\max_{\ket{s}}\matel{s}{A}{s}$ for any $A\ge 0$, in particular $A=e^{tN\wh}$ in Eq.~\eqref{extent_step}).

Combined with Eq.~\eqref{mgf_master}, this bound turns two-setting energy readouts on a finite even ring of $N$ spins into a statistical witness for $\En(\rho)$. Suppose a state $\rho$ (allowing arbitrary spatial correlations) is measured across $m_X$ independent preparations in the $X^{\otimes N}$ basis and $m_Z$ independent preparations in the $Z^{\otimes N}$ basis. Shot $t$ in the $X$ setting yields one chain-averaged magnetization sample $\widehat{x}^{(t)}=N^{-1}\sum_{i=1}^N x_i^{(t)}\in[-1,1]$, while shot $t$ in the $Z$ setting yields one chain-averaged bond sample $\widehat{z}^{(t)}=N^{-1}\sum_{i=1}^N z_i^{(t)}z_{i+1}^{(t)}\in[-1,1]$. Set $\widehat{x}=m_X^{-1}\sum_{t=1}^{m_X}\widehat{x}^{(t)}$, $\widehat{z}=m_Z^{-1}\sum_{t=1}^{m_Z}\widehat{z}^{(t)}$, and $\widehat{s}=\widehat{x}+\widehat{z}$, and let $b_{\mathrm{sys}}\ge 0$ be any known upper bound on total upward readout bias, $\E[\widehat{s}]-s\le b_{\mathrm{sys}}$ ($b_{\mathrm{sys}}=0$ for ideal readout).

Here $\widehat{s}$ sums $m_X+m_Z$ independent whole-chain random variables: $m_X$ terms in $[-m_X^{-1},m_X^{-1}]$ of width $2/m_X$ and $m_Z$ terms in $[-m_Z^{-1},m_Z^{-1}]$ of width $2/m_Z$, whose squared widths sum to $4(m_X^{-1}+m_Z^{-1})$. By the one-sided Hoeffding inequality, with confidence at least $1-\beta$ ($\beta\in(0,1)$),
\begin{equation}\label{eq:S_hoeffding}
 s = \Tr(\wh\rho) \ge s_L \equiv \widehat{x} + \widehat{z} - \sqrt{2\bigl(m_X^{-1} + m_Z^{-1}\bigr)\ln(1/\beta)} - b_{\mathrm{sys}},
\end{equation}
which simplifies to $s_L = \widehat{s} - 2\sqrt{\ln(1/\beta)/m} - b_{\mathrm{sys}}$ for balanced shot counts $m_X=m_Z=m$. Whenever $s_L > 1$, substituting $w=s_L$ and $b=1$ into the $2^r-1$ branch of Eq.~\eqref{mgf_master} certifies
\begin{equation}\label{eq:S_rank_cert}
 \En(\rho) \ge \left\lceil \log_2\!\left(\exp\!\left\{\frac{[N(s_L-1)-1]_+^2}{2(N-1)}\right\} + 1\right) \right\rceil,
\end{equation}
where $[u]_+=\max(u,0)$. At $N=1000$, certifying $s_L\ge 1.20$ gives exponent $199^2/1998\simeq 19.8203$ in Eq.~\eqref{eq:S_rank_cert} and hence $\En(\rho)\ge 29$, as quoted in the Letter; for instance, observing $\widehat{s}=1.25$ across $m_X=m_Z=5000$ unbiased shots gives $s_L\simeq 1.2010 > 1.20$ at $95\%$ confidence ($\beta=0.05$). Moreover, each local pair $A_i\equiv X_i+Z_i Z_{i+1}$ obeys $A_i^2=2I$, so $\wh\le\sqrt{2}\,I$ and hence $\wh\le w I+(\sqrt{2}-w)P_N(w)$ for any $1<w<\sqrt{2}$. Certifying $s\ge s_L$ therefore simultaneously guarantees low-energy spectral weight $\Tr[P_N(w)\rho]\ge [s_L-w]_+/(\sqrt{2}-w)$, giving $\Tr[P_N(1.10)\rho]\ge 0.318$ whenever $s_L\ge 1.20$.

\subsection{Exact finite-ring bound for two stabilizer terms (\texorpdfstring{$\En(\rho)\le 2$}{chi\_ens(rho) <= 2})}
\label{subsec:S4_2}
Whereas $r=1$ states satisfy $s\le 1$ and the $(N+1)$-term state in Eq.~\eqref{flip} achieves an unbounded total critical energy gain $O(\sqrt{N}J)$, it is useful for finite-ring variational benchmarks~\cite{Filip2026} to ask how much gain just two coherent stabilizer terms can produce. Non-orthogonal interference at $r=2$ can exceed $s=1$, but its total critical energy gain across the entire ring remains strictly below $J$ (per-spin gain $<1/N$). Specifically, for every even periodic ring with $N\ge 6$,
\begin{equation}\label{eq:S_rank_two}
 \En(\rho) \le 2 \quad\Longrightarrow\quad
 N(s - 1) \le \frac{6}{1+\sqrt{32}} < 1,\qquad\text{and in particular}\qquad
 s = x + z < 1 + \frac{1}{N}.
\end{equation}
By convexity of $s=\Tr(\wh\rho)$, it suffices to prove Eq.~\eqref{eq:S_rank_two} for any normalized pure state $\ket{\psi}$ in the span of two distinct stabilizer vectors $\ket{u},\ket{v}$ (for a single stabilizer, $\ev{A_i}\le 1$ for every $A_i=X_i+Z_i Z_{i+1}$, giving $s\le 1$). We proceed in three steps.

\emph{1.\ Counting active sites via symplectic pairing.}
Denote by $[\![P]\!]\in\mathbb{F}_2^{2N}$ the unsigned binary symplectic label of an $N$-qubit Pauli operator $P$. Let $\mathcal{S}_{u,v}=\mathcal{S}_u\cap\mathcal{S}_v$ be the subgroup of signed Pauli operators fixing both $\ket{u}$ and $\ket{v}$ with eigenvalue $+1$, and let $K\subset\mathbb{F}_2^{2N}$ be its unsigned symplectic image, of dimension $\dim K = N - k$ with $1\le k\le N$. Because $\mathcal{S}_{u,v}$ fixes $\mathrm{span}\{\ket{u},\ket{v}\}$, any Pauli operator $P$ with $[\![P]\!]\notin K^\perp$ anticommutes with some element of $\mathcal{S}_{u,v}$ and has zero expectation on $\mathrm{span}\{\ket{u},\ket{v}\}$. Define the active set $T=\{i\in\{1,\dots,N\}:[\![X_i]\!],[\![Z_i Z_{i+1}]\!]\in K^\perp\}$ where both summands of $A_i$ commute with $\mathcal{S}_{u,v}$. Outside $T$, at least one summand vanishes on $\mathrm{span}\{\ket{u},\ket{v}\}$ while the other has norm $1$, so $\ev{A_i}\le 1$ for all $i\notin T$.

To bound $|T|$, note that the classes $\{[\![X_i]\!]+K\}_{i\in T}$ commute pairwise and span an isotropic subspace of the $2k$-dimensional nondegenerate symplectic quotient $K^\perp/K$, which has dimension at most $k$. Consequently, the $\mathbb{F}_2$ anticommutation matrix between $\{X_i\}_{i\in T}$ and $\{Z_j Z_{j+1}\}_{j\in T}$, namely $M_{ij}=\delta_{ij}+\delta_{i,j+1}\pmod 2$ ($N+1\equiv 1$), has $\mathbb{F}_2$-rank at most $k$. If $T\subsetneq\{1,\dots,N\}$ is a proper subset, cutting the ring at an omitted site orders $M_{T\times T}$ into a bidiagonal triangular matrix with unit diagonal, forcing $\operatorname{rank}_{\mathbb{F}_2}(M_{T\times T})=|T|\le k$. If instead $T=\{1,\dots,N\}$, the cyclic matrix $M$ has a one-dimensional kernel (the constant vector), giving $N-1\le k$ and hence $|T|\le k+1$ in all cases.

\emph{2.\ Bounding the per-site gain on $\mathrm{span}\{\ket{u},\ket{v}\}$.}
Let $d$ be the intersection dimension of the unsigned stabilizer label spaces of $\ket{u}$ and $\ket{v}$, on which their relative stabilizer signs form a group character. If all signs agree on that intersection, then $d=\dim K=N-k$ and $|\braket{u}{v}|^2=2^{d-N}=2^{-k}$; if some sign differs, then $K$ is its index-$2$ kernel, $d=N-k+1$, and $\braket{u}{v}=0$. Since multiplying $\ket{v}$ by any Pauli operator $P$ preserves its unsigned stabilizer group and alters only signs, setting $c\equiv 2^{-k/2}$ yields $|\matel{u}{P}{v}|\in\{0,c\}$ when $\braket{u}{v}\neq 0$ and $|\matel{u}{P}{v}|\in\{0,\sqrt{2}\,c\}$ when $\braket{u}{v}=0$.

For $k\ge 3$ ($c\le 1/\sqrt{8}$), set $h=c/(1+c)=1/(1+2^{k/2})$ and $L=1+h$, and write $d_u=\matel{u}{A_i}{u}\in\{-1,0,1\}$ and $d_v=\matel{v}{A_i}{v}\in\{-1,0,1\}$. On $\mathrm{span}\{\ket{u},\ket{v}\}$, the operator bound $A_i\le L I$ holds if and only if the $2\times 2$ Hermitian form $(\alpha,\beta)\mapsto\matel{\alpha u+\beta v}{(LI-A_i)}{\alpha u+\beta v}$ is positive semidefinite. Because $L-d_u\ge h>0$ and $L-d_v\ge h>0$ (with $LI$ already carrying the overlap $L\braket{u}{v}$), positivity reduces to the determinant condition
\begin{equation}\label{eq:S_det_cond}
 \bigl|\matel{u}{(A_i - L I)}{v}\bigr|^2 \le (L - d_u)(L - d_v).
\end{equation}
We check Eq.~\eqref{eq:S_det_cond} across the three cases for $(d_u,d_v)$:
\begin{itemize}
 \item \emph{Both $d_u=1$ and $d_v=1$:} Each state is fixed ($+1$ eigenvalue) by one of the two anticommuting summands $P_1=X_i$, $P_2=Z_i Z_{i+1}$. If the same summand fixes both, anticommutation kills the off-diagonal element of the other summand, leaving $\matel{u}{(A_i-LI)}{v}=-h\braket{u}{v}$ of magnitude at most $hc<h$. If opposite summands fix $\ket{u}$ and $\ket{v}$, both off-diagonal elements equal $\braket{u}{v}$, leaving $(1-h)\braket{u}{v}$ of magnitude at most $(1-h)c=h$, whose square satisfies $\le h^2=(L-1)^2$.
 \item \emph{Exactly one of $d_u,d_v$ equals $1$ (say $d_u=1$, $d_v\le 0$):} Subtracting the summand fixing $\ket{u}$ leaves one Pauli matrix element minus $h\braket{u}{v}$, which has magnitude at most $(1+h)c$ when $\braket{u}{v}\neq 0$ and at most $\sqrt{2}\,c$ when $\braket{u}{v}=0$. Since $c\le 1/\sqrt{8}$ implies $1+h<\sqrt{2}$ and $2c(1+c)\le \frac{1}{\sqrt{2}}+\frac{1}{4}<1$, the left-hand side of Eq.~\eqref{eq:S_det_cond} is at most $2c^2 < h < hL \le (L-d_u)(L-d_v)$.
 \item \emph{Neither $d_u$ nor $d_v$ equals $1$ ($d_u,d_v\le 0$):} Here $(L-d_u)(L-d_v)\ge L^2$, while $|\matel{u}{(A_i-LI)}{v}|\le \max\{(2+L)c,2\sqrt{2}\,c\}=(2+L)c$. Because $c\le 1/\sqrt{8}$ gives $c+4c^2\le \frac{1}{2\sqrt{2}}+\frac{1}{2}<1$, substituting $L=1+c/(1+c)$ confirms $(2+L)c\le L$.
\end{itemize}
Thus every site $i\in T$ obeys $\ev{A_i}-1\le h=1/(1+2^{k/2})$ for $k\ge 3$, and $\ev{A_i}-1\le \|A_i\|-1=\sqrt{2}-1$ for $k\in\{1,2\}$.

\emph{3.\ Summing over the ring and sharpness.}
Because $N\ge 6$, any $k\le 4$ satisfies $|T|\le k+1\le 5<N$, forcing $T$ to be a proper subset and hence $|T|\le k$. Summing $\ev{A_i}-1$ over $i\in T$ therefore bounds $N(s-1)$ by $2(\sqrt{2}-1)\simeq 0.8284$ for $k\le 2$, by $3/(1+\sqrt{8})\simeq 0.7836$ for $k=3$, and by $4/5=0.8$ for $k=4$. For $k\ge 5$, $|T|\le k+1$ gives $N(s-1)\le (k+1)/(1+2^{k/2})$, which decreases strictly with $k$ from its $k=5$ value $6/(1+\sqrt{32})\simeq 0.9013 < 1$, proving Eq.~\eqref{eq:S_rank_two}.

To verify sharpness, normalize $\ket{\mathrm{GHZ}_N^+}+\ket{+}^{\otimes N}$ on any even ring $N\ge 4$, where $\ket{\mathrm{GHZ}_N^+}=(\ket{0}^{\otimes N}+\ket{1}^{\otimes N})/\sqrt{2}$ has overlap $\braket{\mathrm{GHZ}_N^+}{+^{\otimes N}}=2^{-(N-1)/2}$ (so $k=N-1$, with shared stabilizer $X^{\otimes N}$). Direct evaluation yields
\begin{equation}\label{eq:S_ghz_plus}
 s = 1 + \frac{1}{1 + 2^{(N-1)/2}}.
\end{equation}
At $N=6$ ($k=5$), Eq.~\eqref{eq:S_ghz_plus} attains $6(s-1)=6/(1+\sqrt{32})$, confirming that the constant in Eq.~\eqref{eq:S_rank_two} is exact. At $N=4$ ($k=3$, where $T=\{1,2,3,4\}$ fills the ring with $|T|=k+1=4$), Eq.~\eqref{eq:S_ghz_plus} instead gives $s=1+1/(1+\sqrt{8})\simeq 1.2612 > 1+1/4$, showing that the threshold $N\ge 6$ is also sharp for $s<1+1/N$. Accompanying verification scripts check all finite-ring identities, two-column entropy bounds, rational interval certificates, and rank-two submatrices numerically.
\end{document}